\documentclass[11pt,letterpaper]{article}

\usepackage[english]{babel}
\usepackage{soul} 
\usepackage[normalem]{ulem}  
\usepackage{setspace}  
\usepackage{xcolor}  
\usepackage{color}  
\usepackage{setspace}  
\usepackage[compact,md]{titlesec}  
\usepackage{textcomp}  
\usepackage[version=4]{mhchem}  
\usepackage{siunitx}  

\usepackage[utf8]{inputenc}  
\usepackage{authblk}  
\usepackage{blindtext}  
\usepackage{xurl}
\usepackage{etoolbox}  
\usepackage{tcolorbox}  
\usepackage[export]{adjustbox}  
\usepackage{subfiles}  

\date{}

\makeatletter
\def\blfootnote{\gdef\@thefnmark{}\@footnotetext}
\makeatother

\usepackage{graphicx}  
\usepackage{pdfpages}  
\usepackage{pgfgantt}  
\usepackage{caption}  
\usepackage{subcaption}  
\usepackage{rotating}  
\usepackage{wrapfig}  
\usepackage{tabularx}  
\usepackage{multirow}  
\usepackage{array}  
\usepackage{longtable}  
\usepackage{makecell}  
\usepackage{colortbl}  

\usepackage{amsmath}  
\usepackage{amsfonts}  
\usepackage{amssymb}  
\usepackage{amsthm}   
\usepackage{esdiff}  
\usepackage{siunitx}  
\usepackage{cancel}  
\usepackage{bm}  

\usepackage{doi}  
\usepackage{hypernat} 
\usepackage{pdfsync}  
\usepackage[sorting=none,backend=biber,maxnames=50,citestyle=numeric-comp]{biblatex}

\usepackage{algorithm}  
\usepackage{algpseudocode}  
\usepackage{listings}  

\titlespacing{\section}{0pt}{1.5ex}{1.5ex}
\titlespacing{\subsection}{0pt}{1.5ex}{1.5ex}
\titlespacing{\subsubsection}{0pt}{1.ex}{1.ex}

\titleformat{\section}[block]
{\center\normalfont\scshape}  
{\textcolor{ucsd_blue}{\thesection}}  
{0.5em}  
{\color{ucsd_blue}}  
[]  

\titleformat{\subsection}[block]
{\normalfont}  
{\textcolor{ucsd_blue}{\thesubsection}}  
{0.5em}  
{\color{ucsd_blue}}  
[]  

\titleformat{\subsubsection}[block]
{\normalfont}  
{\textcolor{ucsd_blue}{\thesubsubsection}}  
{0.5em}  
{\color{ucsd_blue}}  
[]  

\newcommand\preprintheaderandtitle[3]{
    \begin{tcolorbox}[boxrule=0.75pt, arc=2pt, coltext=ucsd_blue, colback=white,colframe=ucsd_gold, fontupper=\rmfamily]
        \footnotesize
        \setstretch{1.25}
        {\textcolor{ucsd_gray}
        {This is the preprint version of the following article:}}

        #1

        \vspace{1mm}

        \textcolor{ucsd_gray}{Published article:} \;
        \url{#2}

    \end{tcolorbox}
    
    \vspace{-6mm}

    {\let\newpage\relax\maketitle}

    \vspace{-6mm}
}
\definecolor{ucsd_blue}{RGB}{24, 43, 73}
\definecolor{ucsd_gold}{RGB}{198, 146, 20}
\definecolor{ucsd_blue_light}{RGB}{0, 98, 155}
\definecolor{ucsd_gold_light}{RGB}{255, 205, 0}
\definecolor{ucsd_gray}{RGB}{116, 118, 120}
\newcommand\p\partial  

\newcommand\f\frac  

\usepackage{booktabs}  
\usepackage{algcompatible}  
\usepackage{tikz}  
\usepackage[section]{placeins}  

\newcommand\preprintheaderandtitlesubmitted[1]{
    \begin{tcolorbox}[boxrule=0.75pt, arc=2pt, coltext=ucsd_blue, colback=white,colframe=ucsd_gold, fontupper=\rmfamily]
        \footnotesize
        \setstretch{1.25}
        {\textcolor{ucsd_gray}
        {This is the preprint version of the following article, which has been submitted for publication and is currently under review:}}

        #1
    \end{tcolorbox}

    \vspace{-6mm}

    {\let\newpage\relax\maketitle}

    \vspace{-6mm}
}

\graphicspath{{./Figures/}}

\begin{document}

\doublespacing

\title{
    \Large\textbf{
        Surface Mesh Deformation for Large-Scale Multidisciplinary \\
        Design Optimization of Aircraft Concepts
    }
}

\author{
    Marius L. Ruh\footnote{PhD Candidate, Department of Mechanical and Aerospace Engineering, mruh@ucsd.edu} \enspace and
    John T. Hwang\footnote{Associate Professor, Department of Mechanical and Aerospace Engineering}
}

\affil{University of California San Diego, La Jolla, CA, 92093}

\renewcommand\Affilfont{\itshape\small}

\begin{refsection}

    \preprintheaderandtitlesubmitted
    {
        Marius L. Ruh and John T. Hwang. Surface Mesh Deformation for Large-Scale Multidisciplinary Design Optimization of Aircraft Concepts. Submitted to AIAA Journal, 2026.
    }

    \begin{abstract}
Aircraft conceptual design explores configuration-level geometric changes.
Large-scale multidisciplinary design optimization can help find an optimal design through efficient adjoint sensitivity analysis, but it requires differentiable computational models that remain robust.
Semi-empirical models satisfy this requirement but neglect important physics.
For aerodynamics, higher-fidelity models offer significant improvements in accuracy but often require conforming surface meshes, which are difficult to maintain under large deformations and near moving intersections.
To address this challenge, we develop a differentiable surface mesh deformation method tailored to large changes of intersecting geometric components.
The method first computes discrete intersection vertices through a one-dimensional bisection method, leveraging signed distance functions.
It then propagates the intersection motion by solving a sparse regularized least-squares problem before projecting the deformed mesh onto the parametric geometry.
When tested on four meshes with large component translations, rotations, and scaling, the method decreases the median scaled Jacobian by at most 1.8\%.
We couple the method to a panel code and Euler CFD to solve a fuel-burn minimization with 44 design variables, achieving a reduction in optimality of two orders of magnitude while satisfying all constraints.
These results suggest the method may enable high-fidelity aerodynamics within adjoint-based workflows for conceptual design.
\end{abstract}

    \section*{Nomenclature}

{\renewcommand\arraystretch{1.0}
\noindent\begin{longtable}{@{}l @{\quad=\quad} p{0.78\textwidth}@{}}
$\mathbf{B}$ & oriented edge-incidence matrix of the surface mesh \\
$\mathbf{C}$ & B-spline control points of a component \\
$\mathbf{K}$ & non-affinity regularization matrix \\
$\mathbf{L}$ & weighted graph Laplacian, $\mathbf{B}^T\mathbf{W}\mathbf{B}$ \\
$\mathbf{S}$ & parametric surface map of a component \\
$\mathbf{W}$ & diagonal matrix of graph edge weights \\
$\mathbf{X}$ & matrix of mesh vertex coordinates \\
$\hat{\mathbf{X}}$ & geometry-induced vertex positions, re-evaluated on the deformed CAD surfaces \\
$\overline{\mathbf{X}}$ & vertex positions after the graph solve and before projection \\
$\mathbf{Z}$ & correction field, $\overline{\mathbf{X}}-\hat{\mathbf{X}}$ \\
$\lambda$ & weight of the non-affinity regularizer \\
$\boldsymbol{\mu}$ & CAD patch index $m$ and parametric coordinates, $(m,u,v)$ \\
$\sigma_e$ & normalized scaled Jacobian of cell $e$ \\
$\phi$ & signed distance function of a component \\
\multicolumn{2}{@{}l}{\emph{Subscripts}} \\
$e$ & mesh cell or graph edge \\
$f$, $p$ & free and prescribed vertices \\
$i$, $j$ & mesh vertices \\
$r$, $t$ & driving and query components of an intersection \\
\multicolumn{2}{@{}l}{\emph{Superscripts}} \\
$0$ & reference (baseline) geometry \\
$d$ & deformed geometry \\
$k$ & load step \\
$*$ & solution of an optimization or root-finding problem \\
\end{longtable}\addtocounter{table}{-1}%
}

    \section{Introduction}
Large-scale multidisciplinary design optimization (MDO) with analytic, adjoint-based sensitivity analysis provides a systematic framework for aircraft design that can efficiently explore high-dimensional design spaces with hundreds to thousands of variables.
Recent advances in computing hardware, automated sensitivity analysis~\cite{Gandarillas_2024}, and MDO frameworks~\cite{gray2019openmdao} have enabled the application of large-scale MDO to a wide range of problems, including high-fidelity aerostructural optimization of tube-and-wing aircraft~\cite{Kenway_2010, Kenway_2014, Gray_2023}, aerodynamic shape optimization of unconventional configurations~\cite{Mader_2013, Gagnon_2014}, and system-level design studies of emerging concepts such as electric vertical takeoff and landing (eVTOL) vehicles~\cite{Ruh_2026, Critchfield_2026}.

A useful way to frame recent progress in MDO is through the multidimensional model-fidelity framework introduced by Venkataraman and Haftka~\cite{Venkataraman_2004}.
It places an MDO study in a three-dimensional space whose axes are model fidelity, design-variable dimension~\cite{Martins_2021}, and problem scope, such as the number of disciplines or design conditions~\cite{Kenway_2014,Ruh_2026,Critchfield_2026}.
Many MDO studies can be placed along one or two of these axes.
High-fidelity aerostructural optimization, for example, increases model fidelity but is often applied to a narrow set of disciplines and focuses primarily on structural and shape design variables.
System-level conceptual MDO increases design scope and dimensionality but often relies on lower-fidelity models.
The MDO community has increasingly worked toward enabling high-fidelity, large-scale, and system-level region at earlier design stages.
This would improve the reliability and interpretability of optimization results and reduce conceptual-design uncertainty, ultimately leading to a more efficient aircraft design cycle~\cite{Martins_2021}.

At the conceptual design stage, the primary objective is to rapidly explore a large design space to identify configurations that satisfy mission, performance, and regulatory requirements~\cite{Raymer_2012, roskam2010aircraft}.
This process involves large geometric variations, including changes in wing planform (e.g., area and aspect ratio), component placement (e.g., tail moment arm), and spatially varying quantities such as twist and camber.
Computational models must therefore remain robust under conceptual-level design changes without sacrificing efficiency or smoothness.

Traditionally, conceptual design methods use semi-empirical and low-fidelity physics-based models that capture first-order sizing effects without requiring a detailed geometric representation.
However, these models are often based on historical data or make simplifying assumptions and therefore have limited applicability to novel configurations.
In contrast, for aerodynamic prediction, higher-fidelity physics-based models are largely configuration-independent and can capture important effects such as component interactions and viscous phenomena~\cite{anderson2010fundamentals}.
They predict aerodynamic field data, such as pressure, over the full configuration based on a consistent discretization of the outer mold line (OML).
As a result, these models compute quantities of interest, such as net forces and moments, using a unified full-configuration representation, rather than relying on empirical interference corrections.

A key challenge in incorporating higher-fidelity aerodynamic models into conceptual design is the need for a high-quality surface mesh.
For multi-component geometries with intersections, many aerodynamic solvers, such as panel codes (e.g.,~\cite{katz2001low}) and unstructured CFD (e.g., SU2~\cite{Economon_2016}), require conforming surface meshes that accurately represent the OML.
During optimization, these meshes must be updated as the geometry changes.
This requirement becomes particularly challenging under large geometric deformations, where component intersections move due to changes in planform variables, component translations and rotations, or scaling operations.
The mesh must remain on the OML and conform to updated intersections, while maintaining acceptable element quality.

Established mesh deformation methods include Laplacian smoothing~\cite{Field1988}, spring analogy~\cite{Batina1990}, and radial-basis-function (RBF) interpolation~\cite{rendall2008efficient}.
They are effective for small to medium deformations on single-component geometries and if the movement of component intersections is known.
However, they are generally not designed to handle large, multi-component geometric changes with evolving intersections, nor are they typically formulated to be differentiable, as required within gradient-based optimization loops.
As a result, conceptual-level large-scale MDO studies are often limited to low-fidelity aerodynamic models such as the vortex lattice method (VLM), which do not require conforming surface meshes but cannot capture full-configuration effects such as fuselage--wing interactions without empirical corrections~\cite{katz2001low}.
This limitation motivates the development of a surface mesh deformation algorithm that is suitable for conceptual design and compatible with large-scale MDO.
Enabling higher-fidelity aerodynamic models at this stage would reduce reliance on empirical corrections and improve the predictive accuracy, leading to more reliable and interpretable optimization results.
Furthermore, increasing the fidelity of conceptual design analyses has the potential to accelerate the overall aircraft design process by reducing the risk of major design changes in later stages.

The goal of this work is to enable full-configuration aerodynamic modeling within large-scale MDO of aircraft concepts under large geometric changes.
To this end, we make two contributions.
First, we develop a differentiable surface mesh deformation algorithm that can robustly handle large geometric changes such as translations, rotations, and scaling of independently parameterized, intersecting components.
The algorithm has three main steps: a one-dimensional bisection method leveraging component signed-distance functions to update discrete intersection vertices; a sparse, regularized graph-Laplacian least-squares solve to propagate intersection motion to the remaining mesh vertices; and a projection step to ensure conformity to the OML.
We validate the algorithm's ability to maintain reasonable mesh quality with no inverted elements under large, conceptual-level design changes, using two representative aircraft configurations: a regional Embraer 175 jet and a general aviation Cessna 208 utility aircraft.
Our second contribution is a demonstration of the algorithm in a gradient-based large-scale MDO study.
We solve a fuel-burn minimization problem for the Embraer configuration with 44 design variables and six constraints, using both a panel code and Euler CFD.
Results show a reduction in optimality and feasibility of two orders of magnitude while satisfying all constraints to practical engineering tolerances, demonstrating the method's use in gradient-based optimization.

The remainder of this paper is organized as follows.
First, we review background concepts related to explicit and implicit geometry representations and existing mesh deformation methods in Sec.~\ref{sec:geometry-background}.
Next, we present the proposed surface mesh deformation algorithm in detail in Sec.~\ref{sec:mesh-deformation-algorithm}.
We then present deformation and optimization studies in Sec.~\ref{sec:validation} and Sec.~\ref{sec: lsdo}, and discuss the implications of the proposed approach for conceptual aircraft design as well as outline directions for future work.

\section{Geometry Representations and Existing Surface Mesh Deformation Algorithms}
\label{sec:geometry-background}
In explicit geometry representations, 3-D objects are typically modeled as a collection of parametric surfaces that define the object's OML~\cite{Haimes_2013, McDonald_2022, Hwang_2012}.
Common choices are tensor-product spline surfaces and triangulations, produced by most computer-aided design (CAD) software.
For design purposes, an efficient and differentiable method to deform the geometry is desirable.
Free-form deformation (FFD) is a frequently used technique~\cite{Sederberg_1986, Kenway_2010, Hajdik_2023}, whereby the parametric surfaces are projected into a tensor-product spline volume, discretized by a coarse lattice of control points.
Implicit geometry representations model the boundary of 3-D objects as the implicitly defined zero-level set of a signed distance function (SDF).
This paradigm has gained popularity due to its ability to generate watertight and memory-efficient functional representations of a geometry~\cite{Park_2019, Marschner_2023, Dunn_2024}.
In this work, we use both explicit and implicit geometry representations.
This section introduces basic concepts from both geometry representations and reviews existing surface mesh deformation approaches in this context.

\subsection{Explicit Geometry Representation}
\label{sec:explicit-geometry}

We represent the aircraft geometry as a collection of independently parameterized components.
For any one component, which may contain several parametric surface patches (we assume B-spline patches, without loss of generality), we write the surface evaluation map as
\begin{equation}
    \mathbf{y}=\mathbf{S}(\boldsymbol{\mu};\mathbf{C}),
    \qquad
    \boldsymbol{\mu}=(m,u,v),
    \label{eq:explicit-surface-map}
\end{equation}
where $m$ is the patch index, $(u,v)\in[0,1]^2$ are normalized parametric coordinates, and $\mathbf{C}$ contains the B-spline control points of that component's OML.
The superscripts $0$ and $d$ denote reference and deformed geometry, respectively, while
we reserve $*$ for solutions of optimization or root-finding problems.

Next, the projection of a point onto a component defined by a set of parametric surfaces is a central operation.
Given a point $\mathbf{x}\in\mathbb{R}^3$, the closest point on the component is determined by the parametric coordinates whose evaluation minimizes the Euclidean distance between the point and the component:
\begin{equation}
    \boldsymbol{\mu}^{*}(\mathbf{x})
    =\arg\min_{\boldsymbol{\mu}}\frac{1}{2}\left\|\mathbf{S}(\boldsymbol{\mu};\mathbf{C})-\mathbf{x}\right\|_2^2 .
    \label{eq:explicit-projection}
\end{equation}
Projections are useful for setup tasks such as mapping mesh vertices from Cartesian space to the parametric space of CAD surfaces.
However, these nonlinear operations can be computationally expensive and require robust implementations to ensure the convergence of nonlinear solvers (e.g., Newton).
In addition, adjoint sensitivity analysis may be discontinuous if the solution to the projection problems crosses surface patch boundaries that are only $C^0$ continuous.
For the present work, we primarily use projections to ensure surface mesh conformity after the graph-Laplacian bulk deformation, and in the distance computation of SDF evaluations.

\begin{figure}[htb]
    \centering
    \begin{subfigure}[b]{0.45\textwidth}
        \centering
        \includegraphics[width=\linewidth]{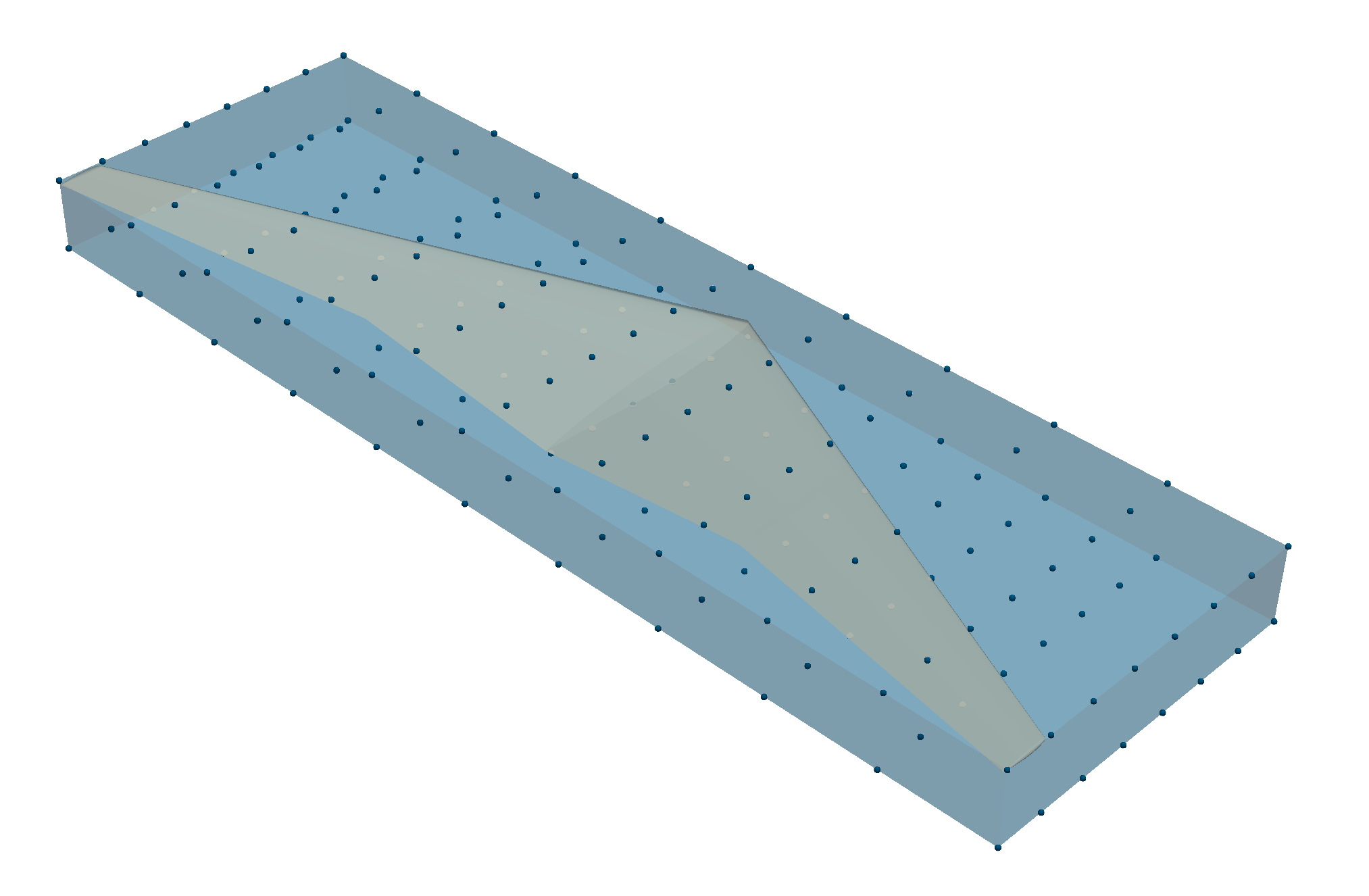}
        \caption{Wing geometry embedded in an FFD block discretized by a structured lattice of control points}
    \end{subfigure}
    \hfill
    \begin{subfigure}[b]{0.45\textwidth}
        \centering
        \includegraphics[width=\linewidth]{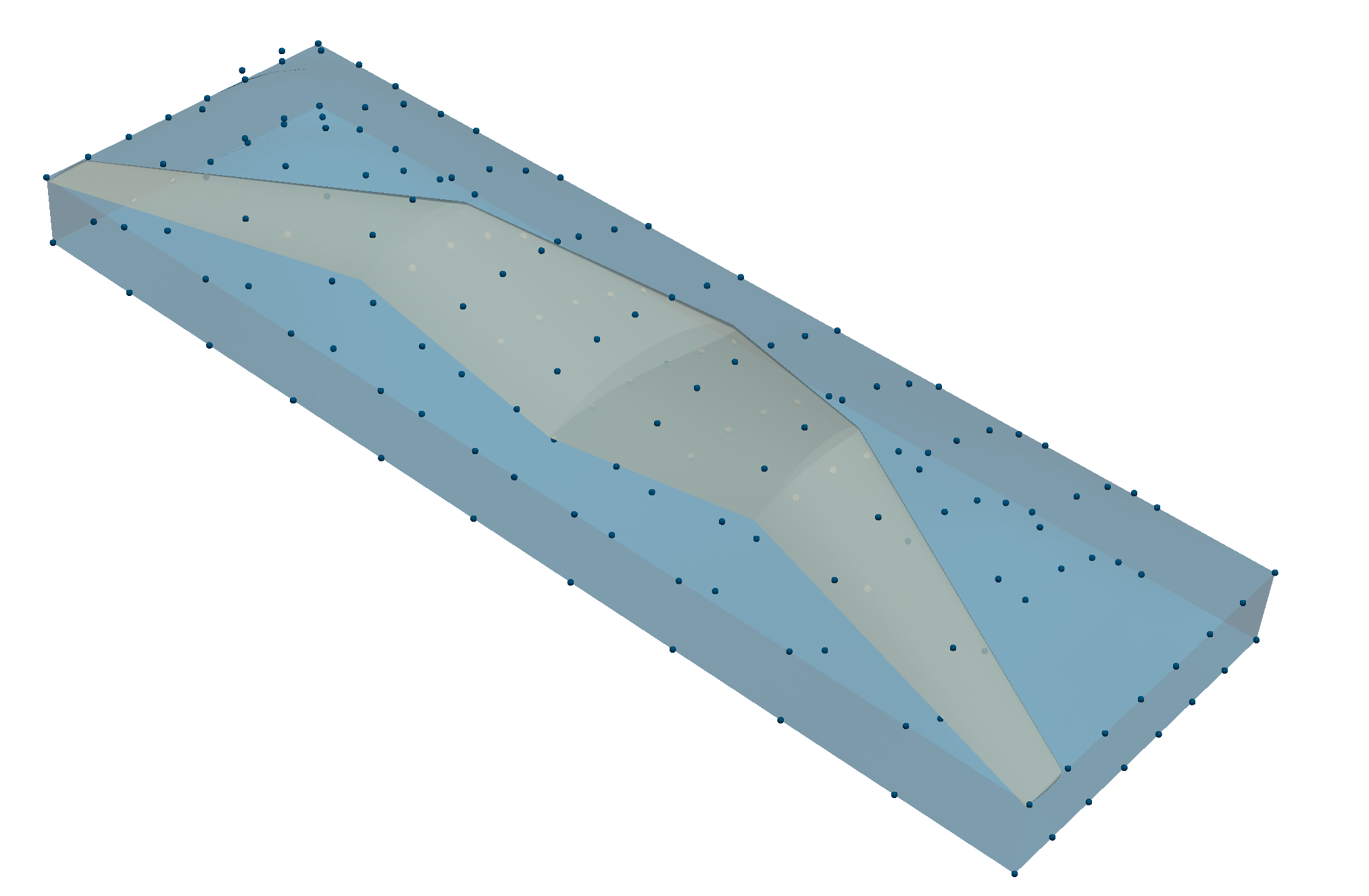}
        \caption{Deformed wing geometry due to perturbations of FFD-block control points}
    \end{subfigure}
    \caption{FFD parameterization: the B-spline geometry is embedded in an FFD volume and deformed by moving the FFD control points.}
    \label{fig:ffd-geometry-manipulation}
\end{figure}

A second important operation is the deformation of the central OML geometry.
The goal is to relate high-level design parameters such as wing area or fuselage length to the central geometry.
As stated before, FFD is an effective approach, operating on a coarse set of control points that discretize a tensor-product spline volume.
The parametric surfaces, specifically their OML control points, are mapped to the parametric space of the FFD volume through projections.
This task is only performed once at setup.
After deforming the FFD volume, the deformed OML is then re-evaluated with the modified OML control points $\mathbf{C}^{d}$, computed from the parametric mapping determined by the projection (Fig.~\ref{fig:ffd-geometry-manipulation}).
The standard approach can be augmented by discretizing FFD volumes with spanwise sections that can independently translate, rotate, and scale, permitting a large degree of geometric flexibility~\cite{AndrewGeoParam}.
An alternative approach to FFD is to transform the control points of individual component geometries directly, e.g., through rigid translations and rotations, scaling, or camber displacements, which can all be expressed as smooth functions of design variables.
The optimization study in Sec.~\ref{sec: lsdo} uses such direct transformations.
Either parameterization supplies the deformed control-point arrays $\mathbf{C}^{d}$ required as inputs to the deformation algorithm.

\subsection{Implicit Geometry Representation}
\label{sec:implicit-geometry}
The main use of SDFs in this work is the computation of the intersection of two intersecting components (see Sec.~\ref{sec:bracketed-intersection}).
For a given component, we denote $\phi(\mathbf{x})$ as the closest signed distance of a point $\mathbf{x}\in\mathbb{R}^3$ to the component's parametric surface, where the distance is measured in the Euclidean norm.
More precisely, the signed distance function can be written as
\begin{equation}
    \phi(\mathbf{x}) = \operatorname{sgn}\!\left[(\mathbf{x}-\mathbf{y})\cdot\mathbf{n}(\mathbf{y})\right]\|\mathbf{x}-\mathbf{y}\|_2,
    \qquad \mathbf{y}=\mathbf{S}(\boldsymbol{\mu}^{*}(\mathbf{x});\mathbf{C}).
    \label{eq:component-sdf}
\end{equation}
Here $\mathbf{n}(\mathbf{y})$ is the consistently oriented unit normal at the selected closest point, $\boldsymbol{\mu}^{*}$ solves Eq.~\eqref{eq:explicit-projection}, and $\phi=0$ on the surface.
In the interior of a smooth patch, normal vectors are computed from the cross-product of the two surface tangents.
However, at non-smooth patch boundaries, such as a sharp trailing edge or a corner where several faces meet, the normal is not unique.
In that case, we use the normal vectors of the incident surface patches to compute an angle-weighted pseudonormal.
This is the weighted sum of the normal vectors of the incident faces, where the weighting is the angle between the two edges of a given face.
The angle-weighted pseudonormal gives the correct inside--outside sign for query points whose closest point on a component lies on an edge or a corner.
This approach works independently of how many faces meet at an edge or corner~\cite{Thurmer_1998,Baerentzen_2005}.

\subsection{Overview of Existing Mesh Deformation Algorithms}
\label{sec:mesh-deformation-survey}

Mesh deformation methods update the positions of mesh nodes after a change in the design geometry.
In conceptual design, it is convenient to describe each component, such as the wing or the fuselage, by its own CAD geometry, parameterized in terms of designer-friendly variables like span, sweep, or fuselage diameter.
This can be preferable to working with a set of trimmed B-spline surfaces, whose trim curves would need to be recomputed as the geometry changes.
For the purposes of conceptual design, a mesh deformation method should therefore accommodate independently parameterized and intersecting components that may undergo large translations, rotations, or scaling, without sacrificing mesh quality, mesh conformity, or differentiability.
This requirement poses a significant challenge that most conventional mesh deformation approaches cannot address.

Most established mesh deformation approaches can be grouped into physics and interpolation-based methods.
Physics-based methods include spring analogies, Laplacian or elliptic smoothing, and mesh motion based on linear elasticity.
These methods are also referred to as ``mesh-based'', as they operate directly on the mesh vertices.
In the standard spring-analogy, mesh edges are represented as linear springs with zero-length rest lengths, and equilibrium is solved for after boundary nodes move~\cite{Batina1990,Blom2000,Zeng2005}.
These methods exploit sparsity and are highly efficient.
The main drawback is that for larger deformations they may require torsional springs, load stepping, or local repair to avoid element inversion.
Next are Laplacian and elliptic smoothing methods, which diffuse boundary displacements through the mesh by solving sparse elliptic partial differential equations (PDEs)~\cite{Field1988,Karman2006}.
Similar to spring analogies, they are highly efficient and scalable to large meshes.
However, they can over-smooth local features and may not preserve quality in highly compressed regions.
Elasticity-based methods are primarily used for volume meshes.
They treat the mesh as a deformable solid and usually provide better element-quality control for large motions, however, at a higher cost~\cite{Stein2004,Tonon2021}.
All three classes can propagate the effect of changing intersections but cannot determine or recompute the intersections themselves.

Interpolation-based approaches construct a smooth interpolant of the displacement field based on prescribed boundary or intersection movement.
The two dominant methods are based on inverse-distance weighting (IDW)~\cite{Luke_2012,Secco_2021} and radial-basis-functions (RBFs), which include thin-plate splines (TPS)~\cite{deBoer2007,Rendall2009}.
In many cases, interpolation-based methods tolerate larger rigid-body motion than physics-based smoothing methods.
They are attractive for MDO because the fitted displacement field interpolant is differentiable.
However, like the physics-based methods mentioned above, IDW and RBF-based methods need the motion of the intersection nodes as input.
In addition, because the interpolated field has no notion of mesh connectivity, interpolated vertices may move off curved or strongly deformed components, requiring re-projection onto the OML to ensure conformity.

For mesh deformation of multi-component configurations within the context of MDO, recent methods address moving component intersections directly.
Martin-Burgos et al.~\cite{MartinBurgos2017} developed a CAD-based approach that recomputes intersection curves between NURBS surfaces and updates the surface mesh's parametric coordinates.
Yildirim et al.~\cite{Yildirim2021b} developed an intersection-aware surface mesh deformation method based on a triangulated surface representation used for computing moving component intersections.
The approach preserves mesh connectivity and was effective in an aerodynamic shape optimization of the intersection of a fuselage with a wing.
Hajdik et al.~\cite{Hajdik2024a} extended this approach to filleted component junctions.
In our previous work~\cite{Ruh2025Aviation,Ruh2025SciTech}, we recomputed explicit intersection curves of independently parameterized, intersecting components and used thin-plate splines to propagate intersection motion through the surface mesh.
These methods directly address the challenge of moving intersections within surface mesh deformation of multi-component configurations but were demonstrated on small-scale geometric changes, rely on triangulations of the OML, or lack adjoint sensitivity analysis.
The present work aims at enabling large configuration-level changes for conceptual design by combining component SDFs, a regularized graph Laplacian, and CAD projections.
The novelty lies in combining these techniques into a robust and differentiable surface mesh deformation method for configuration-level geometry changes.

An important part of the proposed method leverages a regularized graph-Laplacian deformation approach to propagate the motion of changing intersections to the interior of the mesh.
We therefore compare three common methods of using the Laplace operator for mesh deformation.
These approaches can be grouped into iterative smoothing, a finite element solution of the continuous Laplace equation, and the graph Laplacian.
They differ in how the operator is defined and how the result is obtained.

Iterative Laplacian smoothing repeatedly moves each interior vertex toward a weighted average of its neighbors.
This process diffuses the motion of the boundary vertices into the bulk of the mesh~\cite{Field1988}.
The method is simple and does not require the solution of a linear system.
However, it converges slowly on fine meshes and is therefore often truncated after a finite number of smoothing iterations.
This means that for gradient-based optimization, each smoothing iteration must be differentiated, which is undesirable.
In addition, for vertex coordinates on a curved surface, repeated smoothing can also shrink the mesh and move vertices off the surface~\cite{Taubin_1995}.
Lastly, near concave boundaries, iterative smoothing can also produce inverted elements~\cite{Field1988}.

An alternative approach is to use a finite-element discretization of the continuous Laplace equation and solve for the displacement field directly, with prescribed boundary displacements.
An optional diffusivity constant can be used to stiffen the mesh, e.g., in geometrically sensitive regions~\cite{Lohner_1996,Jasak_2006}.
For constant diffusivity, this approach reproduces linear displacement fields exactly and converges under mesh refinement.
However, each element type needs its own basis functions, which is cumbersome on mixed meshes with general polygons.

Lastly, the graph Laplacian approach drops the link to a continuous operator.
It can be interpreted as the Hessian of a weighted sum of squared displacement differences over the mesh edges~\cite{Chung_1997}.
With uniform weights, it reduces to neighbor averaging, a widely used geometry processing technique~\cite{Taubin_1995,Desbrun_1999,Sorkine_2006}.
If edge weights are chosen to be inversely proportional to the edge lengths, the graph Laplacian is equivalent to the linear spring analogy~\cite{Batina1990}.
Unlike in an FEM discretization, the graph Laplacian operator depends only on mesh connectivity and positive edge weights.
This means that triangles, quadrilaterals, and general polygons are treated alike.
The resulting linear system is sparse, symmetric positive definite and has a unique solution.
For the graph weighting used here, consistency with the continuous Laplace operator and linear-field reproduction are not guaranteed on irregular meshes~\cite{Sorkine_2006,Botsch_2008}.

\section{Differentiable Surface Mesh Deformation Algorithm}
\label{sec:mesh-deformation-algorithm}

\begin{figure}[t]
    \centering
    \includegraphics[width=0.96\textwidth]{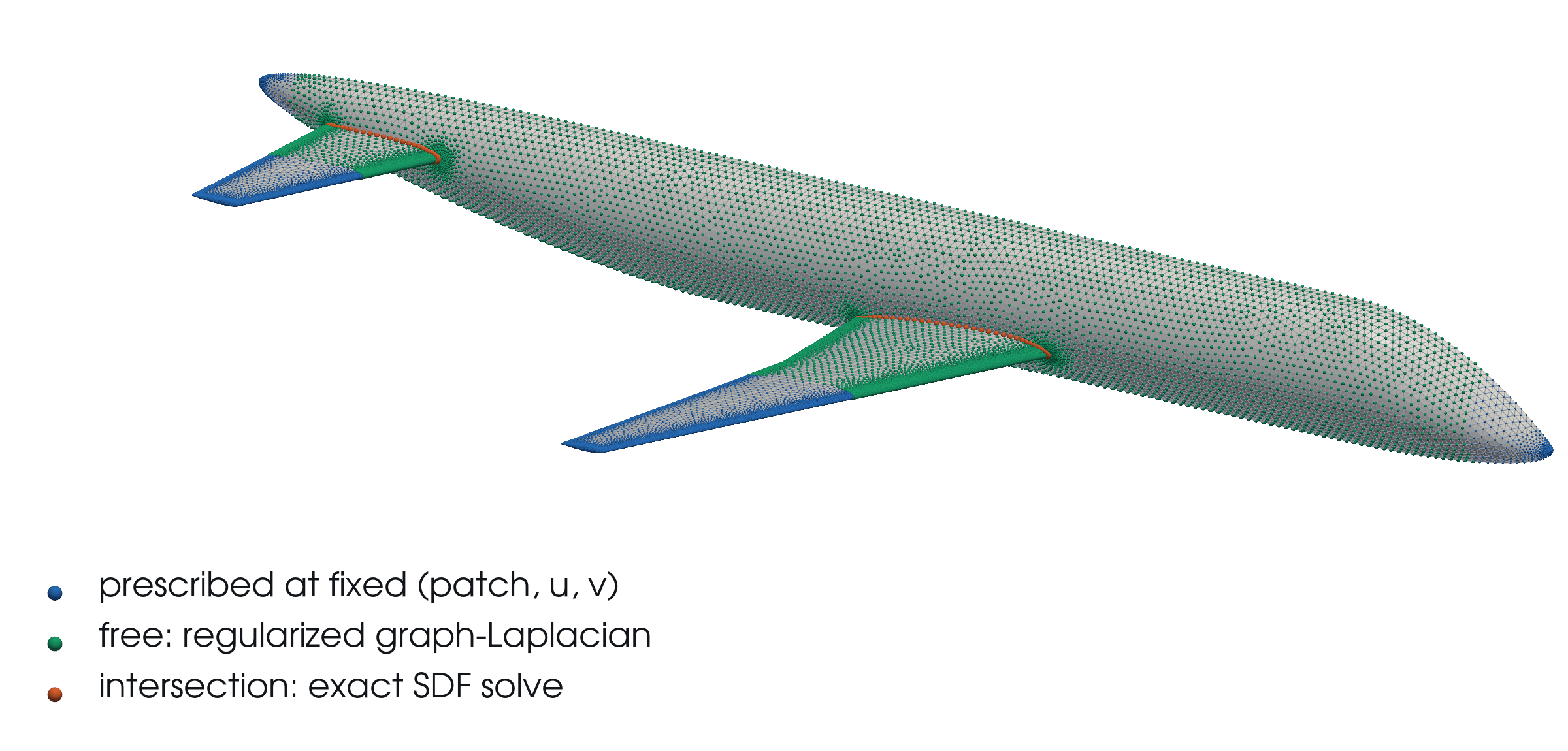}
    \caption{E175 surface-mesh vertex roles.
    Orange seam vertices follow the component-intersection solve, blue fixed-parametric vertices retain their stored parametric coordinates, and green free vertices move through the regularized graph solve.}
    \label{fig:mesh-node-classes}
\end{figure}

This section describes the surface mesh deformation algorithm.
It updates a reference surface mesh with fixed connectivity, starting from the deformed component maps $\mathbf{S}^{d}$ and SDFs $\phi^{d}$ introduced in Sec.~\ref{sec:geometry-background}.
The main challenge lies in recomputing the positions of vertices that lie on changing component intersections and in propagating their motion to the bulk of the mesh.
At setup, we project the mesh onto the CAD geometry and group each vertex into one of three categories shown in Fig.~\ref{fig:mesh-node-classes}: intersection, fixed-parametric, or free graph vertex.
These assignments remain fixed during optimization.
After each geometry deformation, we locate the intersection vertices by a one-dimensional bracketed solve that combines the SDF representation of one component with the explicit parametric representation of the other.
The parametrically fixed vertices are simply recomputed using their evaluation maps with updated OML control points $\mathbf{C}^d$.
A graph-Laplacian approach then computes the remaining free vertices as a correction to the displacement induced by the bulk motion of the individual components.
Finally, we project the (free) vertices back onto the deformed OML.
We denote the pre-projection vertex positions as $\overline{\mathbf{X}}$ and the final mesh as $\mathbf{X}^{d}$.

\subsection{Geometry-Induced Reference Motion}
\label{sec:geometry-reference-motion}
We denote the vertex coordinates of the initial mesh as $\mathbf{X}^0\in\mathbb{R}^{N_v\times3}$ and the B-spline surface control points of the baseline (i.e., undeformed) geometry as $\mathbf{C}^0\in\mathbb{R}^{N_c\times3}$ , where $N_v$ and $N_c$ are the numbers of mesh vertices and control points.
As stated earlier, we project every mesh vertex onto its assigned baseline component (see Eq.~\eqref{eq:explicit-projection}) and store the result as $\boldsymbol{\mu}_i^0=(m_i,u_i^0,v_i^0)$, where $m_i$ is the discrete patch index.
We assemble these parametric coordinates for all mesh vertices and denote $\boldsymbol{\mathcal{Q}}_0=\{\boldsymbol{\mu}_i^0\}_{i=1}^{N_v}$ as the collection of parametric coordinates of all mesh vertices.
During optimization, the control points change, for example through FFD, and we write $\mathbf{C}^d$ for their deformed values.
Re-evaluating the stored coordinates on the deformed geometry gives the geometry-induced vertex positions
\begin{equation}
    \hat{\mathbf{X}}=\mathbf{S}(\boldsymbol{\mathcal{Q}}_0;\mathbf{C}^d).
    \label{eq:geometry-reference-positions}
\end{equation}
For clarity, we assume that the baseline vertices lie on the baseline geometry, $\mathbf{X}^0=\mathbf{S}(\boldsymbol{\mathcal{Q}}_0;\mathbf{C}^0)$.
In practice, CAD tolerances and mesh-generation errors lead to small discrepancies, which the implementation accounts for.

The parametrically fixed vertices (blue in Fig.~\ref{fig:mesh-node-classes}) keep their stored parametric coordinates $\boldsymbol{\mu}_0$ throughout the optimization and take their final positions directly from $\hat{\mathbf{X}}$.
These include vertices near geometrically sensitive features, such as a wing's leading and trailing edges, and vertices sufficiently far away from intersections, such as the outboard region of wing, where the geometry-induced motion needs no correction.
For seam vertices, i.e., ones that lie on an intersection, the parametric coordinates determined at setup are fixed only along one direction (e.g., the chordwise direction) of the driving component, while a one-dimensional root-finding problem along the other direction (e.g., spanwise) determines the updated positions of the intersection vertices, as described in Sec.~\ref{sec:bracketed-intersection}.
For all remaining free vertices (green in Fig.~\ref{fig:mesh-node-classes}), $\hat{\mathbf{X}}$ is a reference rather than a final position.
For these vertices, the graph solve of Sec.~\ref{sec:graph_laplacian_deformation} determines the correction field
\begin{equation}\label{eq: correction field}
    \mathbf{Z}=\overline{\mathbf{X}}-\hat{\mathbf{X}}.
\end{equation}
This represents the difference between the pre-projection graph positions and their geometry-induced positions $\hat{\mathbf{X}}$.
Because $\hat{\mathbf{X}}$ already accounts for the bulk motion of each component and its mesh vertices, the correction only has to resolve small, localized changes near component intersections.

\subsection{Computation of Intersection Vertices}
\label{sec:bracketed-intersection}
Rather than reconstructing full intersection curves, we updated discrete intersection vertices, using only the initial mesh and CAD geometry.
This eliminates the need for choosing a function space and additional steps to recompute the function coefficients of a changing intersection curve.
We assume that the intersection forms a closed 1-D manifold, is only between two manifold component geometries, and does not change topology during optimization.
During setup, we identify the intersection vertices and assign each a driving component $r$ (e.g., the wing) and a query component $t$ (e.g., the fuselage).
For the driving component, we store and fix the parametric coordinates for one of the two parametric directions, while the other serves as a search direction along which we query the SDF of the other component to determine the intersection location.
For example, at a wing--fuselage intersection, the driving component is the wing and the query component is the fuselage.
We hold the chordwise parametric coordinate on the wing fixed and search along the spanwise direction, querying the fuselage's SDF to find a point where its evaluation is zero.
Specifically, if the search is in the interval $v\in[0,1]$, the driving patch index $m_i^0$ and $u_i^0$ remain fixed, forming the following residual:
\begin{equation}
    g_i(v)=\phi_t^{d}\!\left(\mathbf{S}_r^{d}(m_i^0,u_i^0,v)\right),
    \label{eq:seam-residual}
\end{equation}
which we solve for $v_i^*$, such that $g_i(v_i^*)=0$.
The updated seam vertex then is
\begin{equation}
    \mathbf{x}_{i,\mathrm{seam}}^*=\mathbf{S}_r^{d}(m_i^0,u_i^0,v_i^*).
    \label{eq:deformed-seam-point}
\end{equation}
In this paper, SDF queries are evaluated through closest-point projections onto the deformed query component, with the sign determination described in Sec.~\ref{sec:implicit-geometry}.
We note that the search directions are determined at setup and do not have to be the same for different intersections.
A search along $u$ instead holds $v_i^0$ constant and reverses the roles of $u$ and $v$ in Eq.~\eqref{eq:seam-residual}.

\begin{figure}[t]
    \centering
    \includegraphics[width=\textwidth]{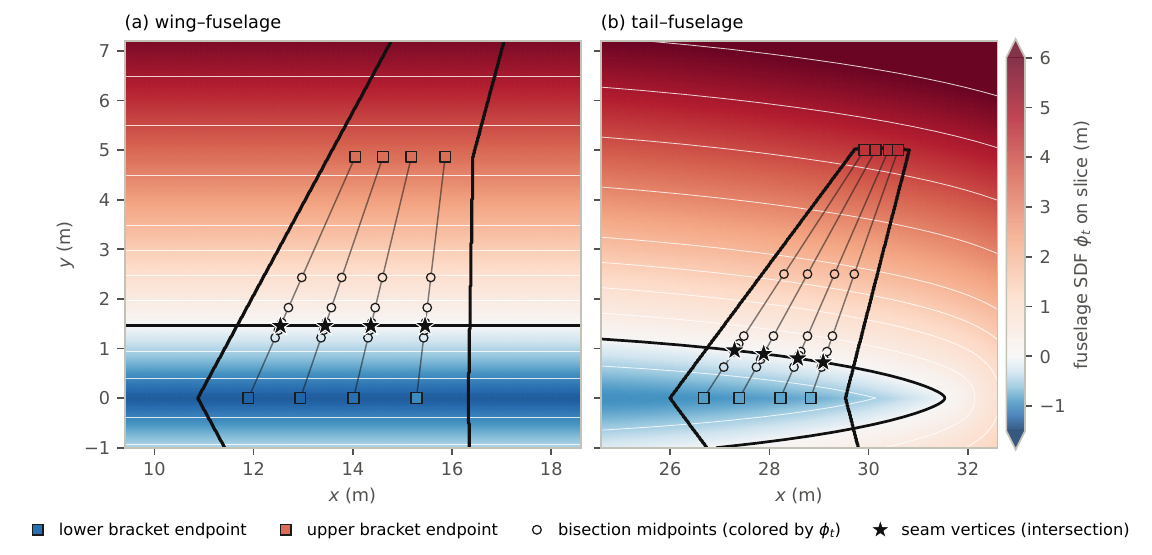}
    \caption{
        Intersection computation via a 1-D bisection for a wing--fuselage (a) and tail--fuselage (b) intersection.
        The search interval defined over the driving component is bisected between the endpoints (squares).
        The background shows SDF contours and the black zero-level set is the fuselage surface.
        The bracket endpoints and the first six midpoints are colored by their SDF values.
        At the bisection interval endpoints, the sign selects the next half-interval that contains the root.
        Black stars indicate the converged solution, which corresponds to points on the intersection.}
    \label{fig:intersection-bisection}
\end{figure}

We assume that the search interval, e.g., $v\in[0,1]$, defines a sign-changing bracket.
Specifically, this means the SDF residuals of Eq.~\eqref{eq:seam-residual}, $g_i(v=0)$ and $g_i(v=1)$, have opposite signs, which implies that a solution exists.
Following the standard bisection procedure, at each bisection step, the signs of $g_i$ at the lower endpoint and midpoint determine which half contains the root.
We illustrate this approach notionally in Fig.~\ref{fig:intersection-bisection} showing the convergence of intersection vertices on a representative test case.
For sensitivity analysis, we apply standard implicit differentiation at the converged solution $g_i(v_i^*)=0$, rather than back-propagating derivatives through each bisection iteration.
In addition to a converged solution, this requires that the residual Jacobian is invertible.
We note that the SDF queries are based on nonlinear projections (see Sec.~\ref{sec:explicit-geometry}), which are wrapped in this bisection approach and must also be differentiable.

\subsection{Graph-Laplacian Surface Mesh Deformation}
\label{sec:graph_laplacian_deformation}

Rather than updating the mesh vertices directly, the graph Laplacian solves for a least-squares correction to the motion implied directly by the parametric geometry.
Large component translations, rotations, and scalings are therefore captured by re-evaluating the parametric geometry, while the least-squares solution determines the free-vertex correction that blends the nonzero corrections at the intersection vertices into the zero corrections at the fixed-parametric vertices.
This is also the main difference from the linear spring analogy, which solves for the full vertex displacements and must therefore directly account for large geometric changes.
The graph Laplacian has two attractive qualities for the present application.
First, it applies directly to mixed polygonal meshes without requiring element-specific basis functions.
Second, with positive edge weights and a subset of prescribed corrections (through the intersection computation and re-evaluation of fixed parametric vertices), the (reduced) graph-Laplacian matrix is symmetric positive definite.
The resulting quadratic optimization problem has a unique solution obtained from a single sparse linear solve, whose factorization can be reused (Sec.~\ref{sec:sparse_graph_solution}).
We augment the least-squares objective with an element-local quadratic penalty on non-affine correction patterns without significantly sacrificing sparsity.

\subsubsection{Least-Squares Mesh Deformation Objective}
From the mesh connectivity we construct the oriented edge-incidence matrix $\mathbf{B}\in\mathbb{R}^{N_e\times N_v}$, where $N_e$ is the number of edges.
Each row corresponds to one edge $(i,j)$ and contains $+1$ in column $i$ and $-1$ in column $j$, so $\mathbf{B}\mathbf{X}^0$ stacks the edge vectors $\mathbf{e}_{ij}=\mathbf{x}_i-\mathbf{x}_j$.
Figure~\ref{fig:incidence-matrix} shows this construction for a small mesh patch.
As implied earlier, we apply $\mathbf{B}$ to the correction field $\mathbf{Z}$ rather than to the vertex coordinates.
The objective therefore measures only how the correction varies across edges rather than changes in the edge vectors themselves.

\begin{figure}[t]
    \centering
    \definecolor{freevertex}{HTML}{CFEBD9}
    \definecolor{prescribedvertex}{HTML}{F9D3BF}
    \begin{tikzpicture}[>=stealth, font=\small,
        vtx/.style={circle, draw, inner sep=0pt, minimum size=15pt},
        edgelabel/.style={fill=white, inner sep=1pt, font=\footnotesize}]
        \node[vtx, fill=freevertex] (v1) at (0, 0) {1};
        \node[vtx, fill=freevertex] (v2) at (2.3, 0.1) {2};
        \node[vtx, fill=freevertex] (v3) at (0.2, 2.0) {3};
        \node[vtx, fill=prescribedvertex] (v4) at (2.5, 1.9) {4};
        \node[vtx, fill=prescribedvertex] (v5) at (1.0, -1.7) {5};
        \draw[->, thick] (v2) -- node[edgelabel] {$e_1$} (v1);
        \draw[->, thick] (v4) -- node[edgelabel] {$e_2$} (v2);
        \draw[->, thick] (v3) -- node[edgelabel] {$e_3$} (v4);
        \draw[->, thick] (v1) -- node[edgelabel] {$e_4$} (v3);
        \draw[->, thick] (v5) -- node[edgelabel] {$e_5$} (v1);
        \draw[->, thick] (v2) -- node[edgelabel] {$e_6$} (v5);
        \node[anchor=west] at (3.6, 0.15) {$\mathbf{B}:\quad\begin{array}{c|rrr|rr}
            & \multicolumn{3}{c|}{\text{free}} & \multicolumn{2}{c}{\text{prescribed}}\\
            & 1 & 2 & 3 & 4 & 5\\ \hline
            e_1 & 1 & -1 & 0 & 0 & 0\\
            e_2 & 0 & 1 & 0 & -1 & 0\\
            e_3 & 0 & 0 & -1 & 1 & 0\\
            e_4 & -1 & 0 & 1 & 0 & 0\\
            e_5 & 1 & 0 & 0 & 0 & -1\\
            e_6 & 0 & -1 & 0 & 0 & 1
        \end{array}$};
    \end{tikzpicture}
    \caption{Oriented edge-incidence matrix $\mathbf{B}$ for a notional mesh with one quadrilateral and one triangle.
    Arrows point from vertex $j$ to vertex $i$, and the free (green) and prescribed (orange) columns represent $\mathbf{B}=[\mathbf{B}_f\;\mathbf{B}_p]$.}
    \label{fig:incidence-matrix}
\end{figure}

For an edge $e=(i,j)$, the area-based weight is
\begin{equation}
    w_e=\begin{cases}
    1,&\chi=0,\\
    \displaystyle\sum_{f\in\mathcal{F}(e)}\max(A_f,A_{\min})^{-\chi},&\chi>0,
    \end{cases}
    \label{eq:edge-weight}
\end{equation}
where $\chi\geq0$ is the area-stiffening exponent, $\mathcal{F}(e)$ is the set of incident faces, $A_f$ is the face area, and $A_{\min}>0$ prevents singular weights.
For $\chi>0$, smaller surrounding elements increase the relative graph stiffness.
In a single-step solve, the weights are based on the reference mesh; in load stepping we recompute them from the preceding projected mesh, as described in Sec.~\ref{sec:graph_load_stepping}.
Next, we denote $\mathcal{E}$ as the set of mesh edges, whose weights are assembled in the diagonal matrix $\mathbf{W}=\operatorname{diag}(w_e)\in\mathbb{R}^{N_e\times N_e}$.
We now establish the quadratic objective, which is the sum of weighted squared norms of correction differences over all mesh edges:
\begin{equation} \label{eq vanilla objective}
    E(\mathbf{Z})=\frac{1}{2}\sum_{(i, j)\in \mathcal{E}} w_{ij}\|\mathbf{z}_i-\mathbf{z}_j\|_2^2 = \frac{1}{2}\|\mathbf{W}^{1/2} \mathbf{BZ}\|_F^2.
\end{equation}
Since part of the correction field is known from the intersection solve and from parametrically fixed mesh vertices, we order the vertices into free ($f$) and prescribed ($p$) sets and introduce the partitions $\mathbf{B}=[\mathbf{B}_f\;\mathbf{B}_p]$ and $\mathbf{Z}=[\mathbf{Z}_f^T\;\mathbf{Z}_p^T]^T$.
This allows us to define the following optimization problem, solving for the correction field over free mesh vertices $\mathbf{Z}_f$.
\begin{equation}\label{eq: vanilla lsq}
    \min_{\mathbf{Z}_f} \frac{1}{2}\|\mathbf{W}^{1/2}\left(\mathbf{B}_f\mathbf{Z}_f+\mathbf{B}_p\mathbf{Z}_p\right)\|_F^2.
\end{equation}
Applying the first-order optimality condition leads to the following solution of the least-squares problem:
\begin{equation}
    \mathbf{Z}_f^* = - \mathbf{L}_{ff}^{-1}\mathbf{L}_{fp}\mathbf{Z}_p,\quad\quad \mathbf{L}_{ff} = \mathbf{B}_f^T\mathbf{WB}_f, \quad \mathbf{L}_{fp} =\mathbf{B}_f^T\mathbf{WB}_p.
\end{equation}
Here $\mathbf{L}=\mathbf{B}^T\mathbf{W}\mathbf{B}$ is the weighted graph Laplacian, and $\mathbf{L}_{ff}$ and $\mathbf{L}_{fp}$ are its free--free and free--prescribed blocks.
For unit edge weights on a regular structured mesh, $\mathbf{B}^T\mathbf{B}$ gives the familiar finite-difference stencil of the Laplace operator.
After computing $\mathbf{Z}_f^*$, the pre-projection vertex positions $\overline{\mathbf{X}}$ can be found from Eq.~\eqref{eq: correction field}.

\subsubsection{Regularization of Non-Affine Nodal Patterns}
The graph-Laplacian solve propagates prescribed corrections in a computationally efficient way.
However, each term in Eq.~\eqref{eq vanilla objective} involves only the correction at the two endpoints of an edge, so the objective does not contain knowledge about arrangement of nodes of a given element (i.e., the shape of an element).
The graph Laplacian approach alone does not directly control the pattern of the correction within a cell.
As Sec.~\ref{sec:current-aircraft-mesh-results} shows, large geometry changes, such as a strong rotation of the horizontal tail relative to the fuselage, can then make polygonal cells non-convex.
For an initially convex polygon, any affine transformation will preserve convexity.
Therefore, an optimal correction field that turns an element non-convex must be non-affine.
Since the correction field $\mathbf{Z} = \overline{\mathbf{X}}-\hat{\mathbf{X}}$ takes into account the geometry-induced position change $\hat{\mathbf{X}}$, which represents the bulk of any non-affine component motion (e.g., rotations, nonlinear scaling), any remaining large non-affine residuals in the correction field can lead to potentially non-convex or inverted elements.
Non-convex cells can degrade the robustness and accuracy of aerodynamic solvers, and inverted elements are often detrimental to solver convergence.
We therefore augment the least-squares objective by formulating a quadratic penalty in terms of the non-affine part of the correction in each cell.
This penalty projects the correction of each cell onto the orthogonal complement of the affine (linearized) approximation over the cell's best-fit plane.

We first center each element of the baseline (initial) mesh.
For an element $\mathbf{X}_e\in\mathbb{R}^{n_e\times3}$ with $n_e$ vertices and rows $(\mathbf{x}_e^i)^T$,
\begin{equation}
    \mathbf{X}_e^c = \mathbf{X}_e - \mathbf{1}_{n_e}\overline{\mathbf{x}}_e^T, \quad\quad \overline{\mathbf{x}}_e=\frac{1}{n_e}\sum_{i=1}^{n_e}\mathbf{x}_e^i,
\end{equation}
where $\mathbf{1}_{n_e}$ is a vector of $n_e$ ones.
The first two right singular vectors $\left[\mathbf{v}_1,\mathbf{v}_2\right]$ of $\mathbf{X}_e^c$ span the best-fit plane of the element and give its planar coordinates
\begin{equation}
    \boldsymbol{\Xi}_e = \mathbf{X}_e^c\left[\mathbf{v}_1,\mathbf{v}_2\right] = \left[\boldsymbol{\xi},\boldsymbol{\eta}\right]\in\mathbb{R}^{n_e\times 2},
\end{equation}
so that row $i$ of $\boldsymbol{\Xi}_e$ is the projected in-plane coordinate $[\xi_i,\eta_i]$ of vertex $\mathbf{x}_i$.
We compute these coordinates once, on the baseline mesh, which is assumed to be of high quality.
This means that the regularization is in terms of baseline elements and adds no cost per design evaluation.

The affine part of the correction over a cell is its first-order Taylor approximation about the cell centroid, $\mathbf{z}_i^e\approx\mathbf{b}+\mathbf{g}_{\xi}\xi_i+\mathbf{g}_{\eta}\eta_i$, where $\mathbf{z}_i^e\in\mathbb{R}^3$ is the correction at local vertex $i$ in physical space.
The vector $\mathbf{b}\in\mathbb{R}^3$ is the (constant) correction at the centroid, where $\xi=\eta=0$, and represents a uniform translation.
The vectors $\mathbf{g}_\xi,\mathbf{g}_\eta\in\mathbb{R}^3$ are the local derivatives of the correction along the planar coordinates $\xi$ and $\eta$.
They describe the linear variation of the correction field across the cell, such as stretching, shearing, or rotation.
Stacking the coefficients as $\boldsymbol{\Theta}=[\mathbf{b}\;\mathbf{g}_{\xi}\;\mathbf{g}_{\eta}]^T\in\mathbb{R}^{3\times3}$ for each vertex, we can compute the best affine element-wise correction $\mathbf{Z}_e\approx\mathbf{P}_e\boldsymbol{\Theta}$ from the least-squares problem
\begin{equation}\label{eq: affine lsq}
    \boldsymbol{\Theta}^* = \operatorname*{arg\,min}_{\boldsymbol{\Theta}}\|\mathbf{P}_e\boldsymbol{\Theta}-\mathbf{Z}_e\|_F^2,
\end{equation}
where $\mathbf{P}_e=[\mathbf{1}\;\boldsymbol{\xi}\;\boldsymbol{\eta}]\in\mathbb{R}^{n_e\times3}$ is the basis evaluation matrix and $\mathbf{Z}_e$ contains the element's vertex corrections.
For a non-degenerate element, $\mathbf{P}_e$ has full rank.
We solve Eq.~\eqref{eq: affine lsq} with the thin QR factorization $\mathbf{P}_e=\mathbf{Q}_e\mathbf{R}_e$, which avoids squaring the condition number of $\mathbf{P}_e$ through the normal equations, and obtain
\begin{equation}
    \boldsymbol{\Theta}^* = \mathbf{R}_e^{-1}\mathbf{Q}_e^T\mathbf{Z}_e \implies \mathbf{Z}_e^{\text{affine}} = \mathbf{Q}_e\mathbf{Q}_e^{T}\mathbf{Z}_e.
\end{equation}
The matrix $\boldsymbol{\Pi}_e=\mathbf{Q}_e\mathbf{Q}_e^T$ is the orthogonal projector onto the range of the basis matrix $\mathbf{P}_e$, and the non-affine residual projector is
\begin{equation}
    \mathbf{H}_e = \mathbf{I}_{n_e} - \boldsymbol{\Pi}_e,
\end{equation}
which maps the correction onto the orthogonal complement of the range of $\mathbf{P}_e$.
This means that $\mathbf{H}_e\mathbf{Z}_e=\mathbf{0}$ for every affine correction, implying that the regularizer only becomes active for non-affine motion.
We note that $\mathbf{H}_e$ is only computed for polygons with four or more vertices.
Since a triangle has only three vertices, the columns of $\boldsymbol{P}_e$ span every possible correction nodal pattern.
This, however, does not imply that triangle transformations are purely affine, since the correction field is in terms of the geometry-induced motion $\hat{\mathbf{X}}$, which can be non-affine and lead to inverted triangles under large deformations.

To formulate the regularized least-squares problem, we assemble the element operators $\mathbf{H}_e$ into the global regularization operator $\mathbf{H}$, partitioned into $\mathbf{H}_f$ and $\mathbf{H}_p$.
Introducing the non-negative penalty coefficient $\lambda$, the regularized version of Eq.~\eqref{eq: vanilla lsq} becomes
\begin{equation}\label{eq: regularized lsq}
    \min_{\mathbf{Z}_f} \frac{1}{2}\|\mathbf{W}^{1/2}\left(\mathbf{B}_f\mathbf{Z}_f+\mathbf{B}_p\mathbf{Z}_p\right)\|_F^2 + \frac{\lambda}{2}\|\mathbf{H}_f\mathbf{Z}_f +\mathbf{H}_p\mathbf{Z}_p\|_F^2.
\end{equation}
Denoting the global regularization matrix $\mathbf{K}=\mathbf{H}^T\mathbf{H}$, the solution of the least-squares problem follows from the first-order optimality conditions as
\begin{equation}
    \mathbf{Z}_f^* = -\left(\mathbf{L}_{ff}+\lambda\mathbf{K}_{ff}\right)^{-1}\left(\mathbf{L}_{fp}+\lambda \mathbf{K}_{fp}\right)\mathbf{Z}_p.
\end{equation}
Because each $\mathbf{H}_e$ acts only on the vertices of one cell, $\mathbf{K}$ couples only vertices that share a cell and keeps the system sparse.
Lastly, $\mathbf{K}$ is positive semidefinite, so $\mathbf{L}_{ff}+\lambda\mathbf{K}_{ff}$ remains symmetric positive definite, allowing for the use of efficient numerical algorithms discussed next.

\subsubsection{Sparse Solution and Factorization Reuse}
\label{sec:sparse_graph_solution}

For fixed mesh connectivity, prescribed vertex sets, positive edge weights, and regularization operators, the matrix
\begin{equation}
    \mathbf{M}
    =
    \mathbf{L}_{ff}
    +
    \lambda\mathbf{K}_{ff}
    \label{eq:coefficient_matrix}
\end{equation}
is constant, sparse and symmetric positive definite.
This permits a sparse Cholesky factorization that can be computed once and reused for subsequent geometry evaluations.
At each optimization iteration, we only need to compute the prescribed correction (from the intersection computation and re-evaluation of parametrically fixed vertices), as well as perform a triangular solve with the previously computed factor of $\mathbf{M}$.
Sparse direct solvers such as CHOLMOD~\cite{Chen_2008} exploit the sparse SPD structure for efficient factorizations and solves.
When graph weights depend on the current mesh coordinates, e.g., during load stepping described in the next section, the graph Laplacian matrix $\mathbf{L}$ changes and the numerical factorization must be recomputed.
However, the sparsity pattern does not change and the symbolic factorization can still be reused.

\subsubsection{Incremental Deformation for Large Geometry Changes}
\label{sec:graph_load_stepping}

For large geometry changes, the deformation can optionally be applied in several load steps.
We linearly interpolate the design variables (e.g., wing translation) between their reference and target values.
The free vertices then move from their previously projected positions $\mathbf{X}_{f,\mathrm{proj}}^{k-1}$ by the geometry-induced increment $\Delta\hat{\mathbf{X}}_f^{k}=\hat{\mathbf{X}}_f^{k}-\hat{\mathbf{X}}_f^{k-1}$ plus a correction increment $\Delta\mathbf{Z}_f^{k}$, and are re-projected onto the OML.
The graph Laplacian of each step uses edge weights recomputed from the previously projected mesh,
\begin{equation}
    \mathbf{W}^{k}=\mathbf{W}\left(\mathbf{X}_{\mathrm{proj}}^{k-1}\right),
    \qquad
    \mathbf{L}^{k}=\mathbf{B}^{T}\mathbf{W}^{k}\mathbf{B},
    \label{eq:current_graph_weights}
\end{equation}
and the correction increment solves
\begin{equation}
    \begin{split}
    \left(
        \mathbf{L}_{ff}^{k}
        +
        \lambda\mathbf{K}_{ff}
    \right)
    \Delta\mathbf{Z}_{f}^{k}
    ={}&
    -
    \mathbf{L}_{fp}^{k}
    \Delta\mathbf{Z}_{p}^{k}
    \\
    &-
    \lambda
    \left(
        \mathbf{K}_{ff}\mathbf{Z}_{f}^{k-1}
        +
        \mathbf{K}_{fp}
        \mathbf{Z}_{p}^{k}
    \right),
    \end{split}
    \label{eq:incremental_regularized_solve}
\end{equation}
where $\Delta\mathbf{Z}_p^{k}=\mathbf{Z}_p^{k}-\mathbf{Z}_p^{k-1}$ is the change in the prescribed correction and $\mathbf{Z}_f^{k-1}$ is the free correction accumulated over the previous steps, with $\mathbf{Z}_f^{0}=\mathbf{0}$ for a CAD-conforming initial mesh.

Because each step starts from the previously projected mesh, the correction accumulates along the load path.
The changing weights require a new factorization of $\mathbf{M}$ at each step, which is the main additional linear-algebra cost of distributing the deformation across multiple load steps.
Due to the additional computational cost, a single step with fixed weights is preferred when it maintains acceptable element quality, while load stepping serves as an optional safeguard for larger geometry changes.

\subsection{Projection onto the OML}
\label{sec:oml-projection}

The graph Laplacian approach does not in general place free vertices exactly on the deformed CAD surfaces.
To ensure OML conformity, we therefore need to project the free vertices.
Rather than considering all parametric surfaces for projection, we restrict projection of vertex $\overline{\mathbf{x}}_i$ to a subset $\mathcal{M}_i$ of eligible patches, determined at setup.
We do this to reduce computational cost and to protect geometrically sensitive features such as the leading and trailing edges of a wing.
This prevents vertices from being projected onto the wrong surface; for example, a mesh vertex that is on the set of lower wing patches in the initial mesh is not allowed to be projected onto an upper wing patch (or onto the fuselage).
Similarly, if desired, we can restrict the projection direction to be only along a certain parametric dimension, e.g., in the spanwise direction.

The projection implementation in this work uses a constrained Newton algorithm that is warm-started (seeded) by projecting onto a triangulation of each parametric surface, whose result directly maps to the corresponding parametric coordinates.
To improve robustness, we consider candidates on parametric patch edges, corners and neighboring patches to return the parametric coordinates with true closest distance.
When a B-spline surface is locally piecewise linear, e.g., at an edge with repeated knots, we treat the two sides as separate smooth spans.
These safeguards are intended to prevent a Newton solver from converging to the wrong branch (i.e., the wrong discrete patch) or from diverging entirely.
Re-fitting piecewise linear B-spline surfaces with higher-order basis functions, avoiding collapsed parametric edges and corners, and ensuring $C^1$ continuity across patch boundaries wherever possible can further improve robustness of the projection and reduce numerical noise when computing adjoint sensitivities.

\subsection{Adjoint Sensitivity Analysis}
\label{sec:differentiability-requirements}

We implement the proposed method in the Computational System Design Language (CSDL)~\cite{Gandarillas_2024}, a graph-based modeling language that constructs a computational graph from the model definition and computes its derivatives using automated adjoint-based sensitivity analysis similar to Google's JAX.
CSDL provides an interface for operations defined by nonlinear residual equations, whose derivatives follow from the implicit function theorem and the residual's partial derivatives.
We use this interface for the 1-D bisection method for the computation of intersection vertices as well as projections, for which we use a Newton solver.
The bisection method wraps projections in the SDF evaluations.
The nonlinear residual of the projection operation is derived from the stationarity condition of Eq.~\eqref{eq:explicit-projection} and can be expressed as
\begin{equation}
    \mathbf{r}(u,v;\overline{\mathbf{x}},\mathbf{C})
    =\mathbf{J}_S(u,v;\mathbf{C})^T
    [\mathbf{S}(u,v;\mathbf{C})-\overline{\mathbf{x}}]=\mathbf{0},
    \label{eq:projection-stationarity}
\end{equation}
where $\mathbf{J}_S=[\partial\mathbf{S}/\partial u\;\partial\mathbf{S}/\partial v]$.
When the local Jacobian $\partial\mathbf{r}/\partial(u,v)$ is nonsingular, the implicit function theorem gives the parametric-coordinate derivative with respect to the OML control points $\mathbf{C}$ and the query point $\overline{\mathbf{x}}$.
The projection problem can be easily modified to only project along a certain parametric or physical (i.e., Cartesian) direction.
It is important to note that if regularity requirements of the OML are not met, the adjoint derivatives may be discontinuous.
For B-spline surfaces, this can happen when the solution lies on a parametric edge with knot multiplicity equal to the degree of the basis functions or when a solution crosses a $C^0$ continuous patch boundary.
If a projection falls onto a degenerate (collapsed) parametric edge or corner, we assign a zero subgradient manually.

\subsection{Summary of Algorithm and Limitations}
\label{sec:algorithmic-properties}

The proposed mesh deformation has three main steps.
The first step is the recomputation of intersection vertices through a 1-D bisection method that combines the explicit geometry representation of a so-called ``driving'' component with the implicit SDF representation of a ``query'' component.
For this approach to work reliably, we require that the intersection is a closed 1-D manifold whose topology does not change throughout the optimization.
Changes in the intersection topology would likely require re-meshing and re-starting of the optimization.
In addition, the parametric bracket used to define the interval for the bisection is fixed at setup and must always contain a unique solution.
While this is the case for many practical cases, such as a wing--fuselage or strut--wing intersection, the geometry parameterization must accommodate this requirement for all desired design changes.

The second step is to propagate the motion of changing intersections as well as the geometry-induced reference motion of the parametrically fixed mesh vertices (i.e., the blue vertices in Fig.~\ref{fig:mesh-node-classes}) to the remaining mesh nodes.
We use a sparse graph-Laplacian approach that solves for the correction field rather than the displacement directly.
This correction field is the difference between the geometry-induced reference motion determined by re-evaluating all (free) vertices from their initial parametric coordinates and their final, pre-projection position.
By off-loading the bulk motion of the mesh to the geometry parameterization and deformation, the graph-Laplacian approach is less prone to element inversion and degradation, while keeping vertices close to the OML.
The graph edge weights are inversely proportional to the adjacent face areas, allowing smaller elements near important features, such as the leading edge of a wing, to have a larger stiffness to avoid element degradation.
For large deformations, however, elements may become non-convex or invert.
A regularization term for polygonal elements with four or more sides penalizes non-affine corrections, helping prevent element inversion and non-convex (reflex) corners.
In addition, load stepping, which divides the desired high-level geometric changes into smaller steps, may prevent mesh degradation, at the cost of repeated intersection computations, matrix factorizations, and edge weight computations.
In general, however, there are no mathematical guarantees for always producing valid mesh elements, which would require a nonlinear approach such as log-barrier functions, sacrificing the robustness and computational efficiency of the current approach.
It is important to note that the results of the proposed regularized graph Laplacian approach are strongly dependent on the quality of the initial mesh.
We assume that the initial mesh does not have any invalid elements and is of acceptable quality; the proposed method is not aimed at smoothing or correcting mesh defects of the initially provided mesh.

The third step is a projection of the free vertices, deformed by the graph Laplacian, onto the OML.
This projection step requires solving a nonlinear optimization problem as discussed in Sec.~\ref{sec:explicit-geometry}.
Solving the projection problem robustly is important, because convergence failure may lead to element inversion if the projection identifies the wrong surface patch or region.
We describe some of the safeguards to avoid projection failures in Sec.~\ref{sec:oml-projection}.
In addition, non-converged projections also introduce numerical noise since the correct adjoint sensitivity analysis requires the conditions of the implicit function theorem to hold.
Numerical noise due to projections may also be introduced if the solution to the projection problem crosses parametric surface patches with $C^0$ continuity, or lies on a collapsed edge where the surface Jacobian is ill-defined.
The results of the large-scale MDO study in Sec.~\ref{sec: lsdo} suggest that numerical noise due to discontinuous projections may prevent optimizers from converging tightly to tolerances below $1\times10^{-3}$.
Lastly, Algorithm~\ref{alg:surface-mesh-deformation} summarize the major steps of the proposed method.

\begin{algorithm}[t]
\caption{Surface mesh deformation for independently parameterized, intersecting components}
\label{alg:surface-mesh-deformation}
\begin{algorithmic}[1]
\Statex \textbf{Input:} Initial mesh and setup metadata (parametric coordinates); deformed OML control points $\mathbf{C}^d$.
\Statex \textbf{Output:} Deformed mesh vertices $\mathbf{X}^{d}$.
\State Re-evaluate vertex positions from their stored parametric coordinates (Eq.~\eqref{eq:geometry-reference-positions}) to obtain the geometry-induced reference motion $\hat{\mathbf{X}}$.
\State Solve 1-D component-SDF residual to determine updated intersection vertices, Eq.~\eqref{eq:seam-residual}.
\State Propagate intersection and reference motion to remaining mesh through sparse graph Laplacian with element-local non-affinity regularization, Eq.~\eqref{eq: regularized lsq}.
\State If needed, apply load steps with updated graph edge weights and projection after each step, Eq.~\eqref{eq:incremental_regularized_solve}.
\State Project vertices back onto CAD patches, Sec.~\ref{sec:oml-projection} to ensure conformity.
\end{algorithmic}
\end{algorithm}

\section{Validation}\label{sec:validation}
We evaluate the full surface mesh deformation algorithm on several aircraft surface meshes of two representative configurations, a regional jet (Embraer 175) and a utility aircraft (Cessna 208) for large geometric changes, similar to those encountered at the conceptual design stage.
Several mesh quality metrics measure the algorithm's ability to maintain valid elements and avoid inverted elements.
We also measure the effect of the non-affinity regularizer on the same cases and report execution times.

\subsection{Aircraft Surface Mesh Results}
\label{sec:current-aircraft-mesh-results}
\begin{figure}[t]
\centering
\begin{subfigure}[b]{0.49\textwidth}
    \centering
    \includegraphics[width=\linewidth]{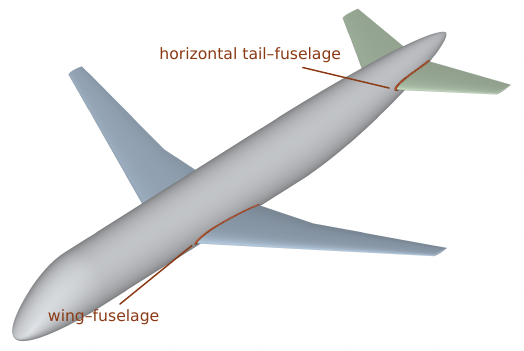}
    \caption{Embraer E175, viewed from above}
    \label{fig:aircraft-cad-e175}
\end{subfigure}\hfill
\begin{subfigure}[b]{0.49\textwidth}
    \centering
    \includegraphics[width=\linewidth]{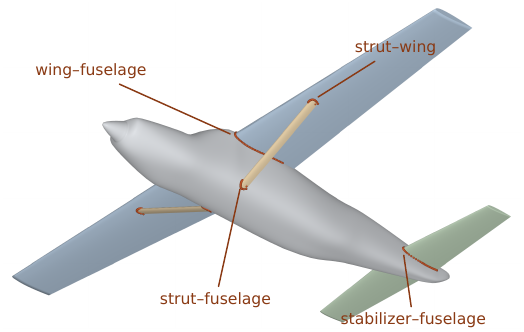}
    \caption{Cessna 208, viewed from below}
    \label{fig:aircraft-cad-c208}
\end{subfigure}
\caption{CAD geometries of the two test configurations, colored by component.
Orange points mark the intersection vertices of the intersections tested in this section.}
\label{fig:aircraft-cad}
\end{figure}

We evaluate the surface mesh deformation method on the two aircraft configurations shown in Fig.~\ref{fig:aircraft-cad}.
The first is the Embraer E175, a regional jet with a low, swept wing and a conventional horizontal tail.
For this study, we test large-scale geometric changes that affect the wing--fuselage and horizontal-tail--fuselage intersections.
Second is the Cessna 208, a high-wing general-aviation aircraft with a strut that braces the wing.
We use this test to evaluate geometry changes near a different type of intersection, between the strut and the wing.
Specifically, the wing is the query component while the strut is the driving component, meaning we evaluate the wing SDF along the strut to recompute the strut--wing intersection (Sec.~\ref{sec:bracketed-intersection}).
In addition, this intersection is near the wing's leading edge, an important region where mesh quality has a substantial impact on the accuracy of the aerodynamic solution.

\subsubsection{Quality measures.}
For a three-dimensional face $e$ with $n_e$ vertices, we use its normalized minimum signed scaled corner Jacobian,
\begin{equation}
\sigma_e=\frac{\min_i\sigma_{e,i}}{\sin\theta_{n_e}},\qquad \theta_{n}=\frac{(n-2)\,\pi}{n},
\label{eq:aircraft-normalized-scaled-jacobian}
\end{equation}
where
\begin{equation}
\sigma_{e,i}=\frac{\mathbf{n}_e\cdot\left[(\mathbf{x}_{e,i}-\mathbf{x}_{e,i-1})\times(\mathbf{x}_{e,i+1}-\mathbf{x}_{e,i})\right]}{\|\mathbf{x}_{e,i}-\mathbf{x}_{e,i-1}\|_2\,\|\mathbf{x}_{e,i+1}-\mathbf{x}_{e,i}\|_2}.
\label{eq:aircraft-scaled-jacobian}
\end{equation}
Here $\mathbf{n}_e=\mathbf{A}_e/\|\mathbf{A}_e\|_2$ is the unit normal of the face in its current position, computed from its area vector $\mathbf{A}_e=\frac{1}{2}\sum_i\mathbf{x}_{e,i}\times\mathbf{x}_{e,i+1}$.
For a planar cell, $\sigma_{e,i}$ is the sine of the corner angle, and $\theta_{n}$ is the interior angle of the regular $n$-gon, so $\sigma_e=1$ for a regular cell of any type and no cell exceeds this value.
For triangles and quadrilaterals, $\sigma_e$ is the standard scaled Jacobian~\cite{Knupp_2001,Stimpson_2007}.
The normalization extends the scaled corner Jacobian consistently to cells with more vertices.
A value $\sigma_e\leq0$ means that at least one corner is reversed relative to the orientation of the initial element.
For a triangle, this means the cell is inverted, while a polygon with four or more vertices can maintain its orientation while one or more of its corners become reflex, making the element non-convex.
Because a face's own normal reverses together with the face, we call a cell inverted if $\mathbf{A}_e$ reverses relative to the unit normal $\mathbf{n}_e^0$ of the baseline face, or if its edges cross each other in the plane normal to $\mathbf{n}_e^0$.
We call a cell non-convex if $\sigma_e\leq0$ but it is not inverted.
Finite-element codes with bilinear quadrilaterals treat both classes as invalid~\cite{Knupp_2001}.
For the panel and finite-volume CFD solvers targeted here, while non-convex mesh elements are undesirable, they have a less severe impact on the flow solution than collapsed or inverted elements.

Because the method targets meshes for CFD and panel solvers, we also report the equiangle skewness $q_e$ used by common CFD meshing tools~\cite{ANSYS_Fluent}, which compares the largest and smallest interior angles of a cell, measured about $\mathbf{n}_e$, with the interior angle $\theta_{n_e}$ of a regular polygon with the same number of vertices.
It is 0 for a regular cell of any type, approaches 1 as a corner collapses or flattens, and exceeds 1 at a reflex corner.
For CFD meshes, the maximum skewness is recommended to be below about 0.95~\cite{ANSYS_Fluent}.
We also report the warpage $\psi_e$ of mesh elements, which is the largest angle between the face normal $\mathbf{n}_e$ and the normal of any triangle formed by connecting an edge of an element to its centroid.
Strongly warped surface elements can lead to a loss of accuracy of the aerodynamic flow solution~\cite{katz2011mesh}.
Finally, we measure the neighbor size ratio $\gamma_e$, which is the largest area ratio between an element and its neighbors.
Similar to highly warped elements, large values of $\gamma_e$ may degrade solver accuracy~\cite{ANSYS_Fluent}.

\subsubsection{E175 Configuration.}
The E175 case applies one deliberately large geometry change to four discretizations of the same outer mold line: a quad-dominant panel mesh and three CFD wall meshes, which are triangulated, quad-dominant, and hex-dominant.
The hex-dominant mesh consists mostly of pentagons, hexagons, and heptagons.
In terms of geometry changes, the wing translates aft by 4.2 m, rotates by $7^\circ$, and grows in reference area from 70 to 88 m$^2$ at a fixed aspect ratio.
The horizontal tail rotates by $-14.4^\circ$, opposite to the wing, and the fuselage diameter increases by 24\%.
All runs use two load steps, with an area-stiffening exponent of $\chi=1.5$ (see Eq.~\eqref{eq:edge-weight}), a $y=0$ symmetry constraint, and a regularization weight of $\lambda=200$, which has no effect on the triangulated mesh (see Sec.~\ref{sec:graph_laplacian_deformation}).

\begin{figure}[t]
\centering
\includegraphics[width=\textwidth]{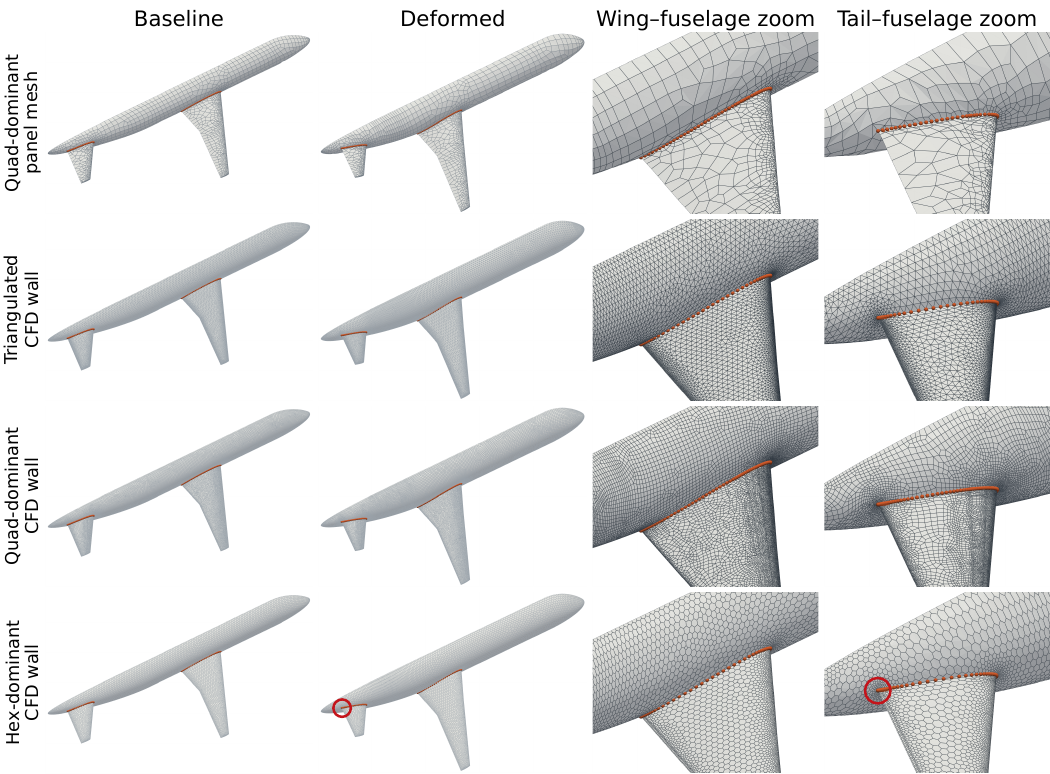}
\caption{Four E175 surface discretizations before and after the common geometry change: 4.2-m aft wing translation, $7^\circ$ wing rotation, 70-to-88-m$^2$ wing area, $-14.4^\circ$ tail rotation, and 24\% fuselage widening.
Rows show the quad-dominant panel mesh and the triangulated, quad-dominant, and hex-dominant CFD meshes.
Orange points show intersection vertices.
The red ring marks the single non-convex cell in the hex-dominant mesh, which is too small to resolve at this scale.}
\label{fig:e175-mesh-views}
\end{figure}

\begin{figure}[t]
\centering
\includegraphics[width=0.9\textwidth]{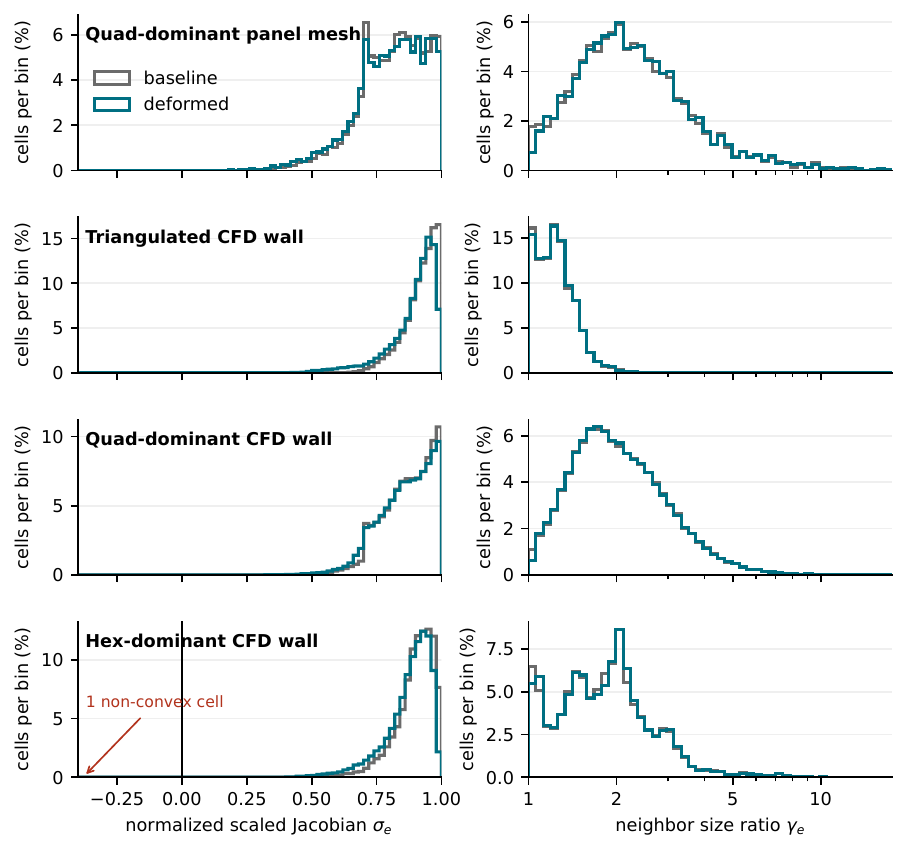}
\caption{E175 surface-cell quality for the four discretizations of Fig.~\ref{fig:e175-mesh-views}.
The left column shows the normalized scaled Jacobian $\sigma_e$ and the right column the neighbor size ratio $\gamma_e$ on a logarithmic scale, before and after the deformation.
Each bar gives the percentage of that mesh's cells in its bin.
The hex-dominant mesh's single non-convex cell is annotated because its fraction is too small to visualize.}
\label{fig:e175-quality-distributions}
\end{figure}

All CAD projections converge, and no cell inverts on any of the four meshes (Table~\ref{tab:current-aircraft-quality}, Figs.~\ref{fig:e175-mesh-views} and \ref{fig:e175-quality-distributions}).
In addition, all elements of the panel, triangulated, and quad-dominant meshes remain convex, and their worst elements barely change according to all quality measures.
For the hex-dominant mesh, one element near the trailing edge of the horizontal stabilizer, at the intersection with the fuselage, turns slightly non-convex.
We note that this element is already nearly non-convex in the baseline mesh.
For the deformed meshes, the overall distributions of the normalized scaled Jacobian and neighbor size ratios (see Fig.~\ref{fig:e175-quality-distributions}) are comparable to the baseline meshes with only minor degradation in mesh quality.
The equiangle skewness measure confirms this trend as its median rises by at most 0.02 and the maximum stays near 0.85, below the recommended threshold of 0.95~\cite{ANSYS_Fluent}.
Only the hex-dominant mesh exceeds 1, at its single non-convex cell, whose baseline value was already 0.95.
Lastly, the increase in cell warpage $\psi_e$ with respect to the baseline mesh is reasonably small, as the 99th percentile rises by at most $1.7^\circ$ and the maximum by at most $3^\circ$.
We note that these results represent surface-mesh deformation tests only, and that for CFD, the volume mesh deformation plays an equally important role.
Given the ability of the proposed method to maintain reasonable surface mesh quality under severe deformations, state-of-the-art volume mesh deformation strategies can propagate these changes to the volume mesh, as we show in Sec.~\ref{sec:aero-models-meshes}.

\subsubsection{C208 Configuration.}
This test case moves the strut--wing attachment outboard by 6\% of the 15.75-m wing span, equivalent to 0.945 m, while the wing and fuselage components stay fixed.
We use one load step, an area-stiffening exponent of $\chi=1.5$, and a regularization weight of $\lambda=200$.
Because the strut attaches to the wing near its leading edge, a geometrically sensitive area, we allow wing vertices near the leading edge to only move in the spanwise direction and fix their chordwise coordinates in order to avoid element inversion near the leading edge.
We also apply this safeguard to the trailing edge.

\begin{figure}[t]
\centering
\includegraphics[width=\textwidth]{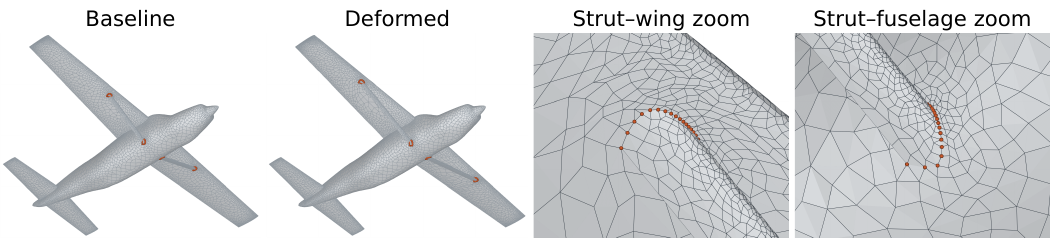}
\caption{C208 surface mesh before and after the 6\% (0.945-m) outboard shift of both strut--wing attachments, viewed from below the aircraft.
The last two columns enlarge the deformed strut--wing and strut--fuselage junctions of the right strut.
Orange points identify strut--wing and strut--fuselage intersection vertices.}
\label{fig:c208-strut-views}
\end{figure}

\begin{figure}[t]
\centering
\includegraphics[width=0.9\textwidth]{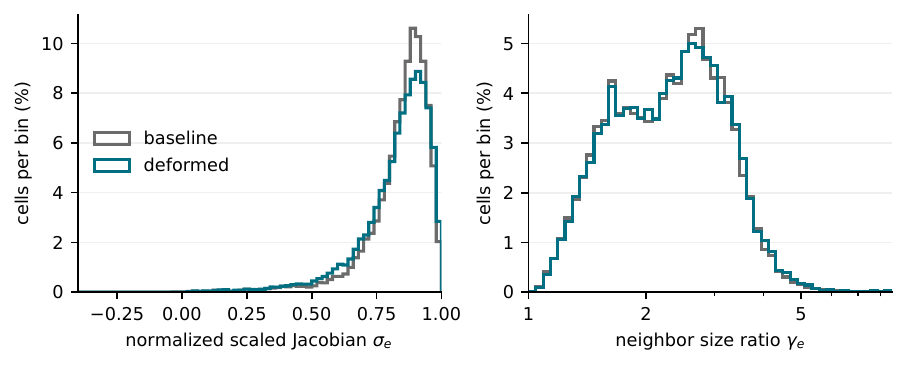}
\caption{C208 surface-cell quality for the 6\% (0.945-m) outboard attachment shift: normalized scaled Jacobian $\sigma_e$ (left) and neighbor size ratio $\gamma_e$ (right), before and after the deformation.
Each bar gives the percentage of cells in its bin.
Three cells that are already non-convex in the input mesh are excluded.}
\label{fig:c208-quality-distributions}
\end{figure}

As in the E175 test case, all CAD projections converge, and the deformation creates no non-convex or inverted cells (Fig.~\ref{fig:c208-strut-views}, Table~\ref{tab:current-aircraft-quality}, and Fig.~\ref{fig:c208-quality-distributions}).
The distributions of the normalized scaled Jacobian and neighbor size ratio show reasonable mesh quality, with the deformation actually improving the minimum scaled Jacobian from 0.009 to 0.018.
We note that the baseline mesh already contains 90 cells with a skewness above 0.9 and the deformation does not introduce elements that are more skewed.
Likewise, the largest warpage of $76^\circ$ is already present in the baseline mesh and does not change.
We note that without the trailing-edge restriction mentioned above, elements near the wing trailing edge become non-convex due to the motion of the strut.
In addition, the direct geometry parameterization used for this test case limits the outboard shift of the strut to about 7.5\%.
This is because the strut's wing end translates at a constant height while the wing height varies (due to its dihedral), causing the strut attachment to ultimately move out of the wing.
To enable larger translations of the strut, a geometry parameterization that keeps the strut end firmly inside the wing, such as the implicit nonlinear parameterization of Fletcher and Hwang~\cite{AndrewGeoParam}, is necessary.

\subsubsection{Effect of the regularizer.}
\begin{figure}[t]
\centering
\includegraphics[width=\textwidth]{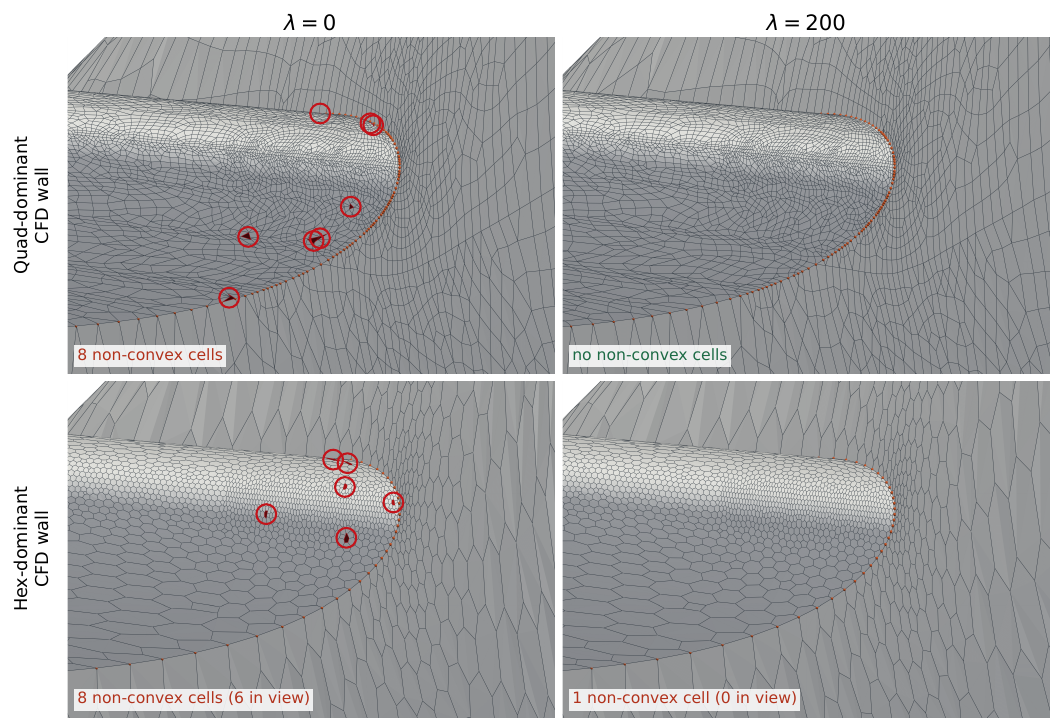}
\caption{Leading-edge root of the horizontal tail on the deformed quad- and hex-dominant E175 meshes, viewed from below and ahead, without ($\lambda=0$) and with ($\lambda=200$) the non-affinity regularizer.
Non-convex cells are filled red and circled.
Orange points represent tail--fuselage intersection vertices.
Counts include non-convex cells outside the view, such as the single hexagon at the tail trailing-edge root for $\lambda=200$.}
\label{fig:regularizer-tail-root}
\end{figure}

Table~\ref{tab:regularizer-effect} shows the results of disabling the regularizer on every mesh containing non-triangular elements for the same deformation test cases as above.
Without the regularization, the deformation leads to 8 non-convex elements on both the quad- and hex-dominant E175 meshes and 16 on the C208 mesh.
With a regularization constant of $\lambda=200$, no additional cells become non-convex on the E175 quad-dominant CFD mesh or the C208 mesh, and only the single non-convex hexagonal element discussed above remains on the hex-dominant mesh.
For the panel mesh, all elements remain convex in both cases, but the regularizer raises the worst scaled Jacobian from 0.10 to 0.19, a substantial improvement.
To view the effect of the regularizer from a different angle, we can look at the first and fifth percentiles of the scaled Jacobian, which barely change.
This means that the regularizer primarily improves the worst elements rather than the bulk of the distribution.
For the E175 test case, nearly all of the non-convex cells lie at the leading-edge root of the horizontal tail, where the combination of the tail rotation and increase in fuselage diameter affects the mesh most strongly.
Figure~\ref{fig:regularizer-tail-root} shows this region with and without the regularizer.

\begin{table}[t]
\centering
\caption{Surface-cell quality for the aircraft deformation test cases.
Warpage $\psi_e$ is in degrees and does not apply to the all-triangle mesh.
N.c.\ counts cells made non-convex by the deformation; no cell inverts.}
\label{tab:current-aircraft-quality}
\footnotesize
\setlength{\tabcolsep}{2.3pt}
\begin{adjustbox}{max width=\textwidth}
\begin{tabular}{lrlrrrrrrrrrr}
\toprule
Case & Cells & Stage & Min.\ $\sigma_e$ & P5 $\sigma_e$ & Median $\sigma_e$ & Median $q_e$ & Max.\ $q_e$ & P99 $\psi_e$ & Max.\ $\psi_e$ & P99 $\gamma_e$ & Max.\ $\gamma_e$ & N.c. \\
\midrule
E175 panel, quad-dom. & 7,331 & Baseline & 0.186 & 0.578 & 0.826 & 0.357 & 0.846 & 10.1 & 21.3 & 9.40 & 21.2 & -- \\
 & & Deformed & 0.186 & 0.548 & 0.820 & 0.364 & 0.846 & 10.2 & 24.2 & 9.59 & 21.5 & 0 \\
E175 CFD, triangulated & 69,942 & Baseline & 0.187 & 0.787 & 0.935 & 0.099 & 0.845 & -- & -- & 1.93 & 6.9 & -- \\
 & & Deformed & 0.187 & 0.688 & 0.919 & 0.121 & 0.844 & -- & -- & 1.93 & 6.9 & 0 \\
E175 CFD, quad-dom. & 115,868 & Baseline & 0.188 & 0.707 & 0.881 & 0.297 & 0.844 & 4.4 & 20.1 & 5.87 & 28.3 & -- \\
 & & Deformed & 0.188 & 0.678 & 0.874 & 0.307 & 0.846 & 4.5 & 19.8 & 5.85 & 29.5 & 0 \\
E175 CFD, hex-dom. & 40,706 & Baseline & 0.053 & 0.747 & 0.911 & 0.133 & 0.956 & 8.8 & 28.0 & 5.60 & 41.4 & -- \\
 & & Deformed & $-0.381$ & 0.683 & 0.895 & 0.155 & 1.321 & 10.5 & 29.5 & 5.60 & 44.2 & 1 \\
\midrule
C208 & 30,627 & Baseline & 0.009 & 0.599 & 0.869 & 0.299 & 0.994 & 20.4 & 76.4 & 4.61 & 20.1 & -- \\
 & & Deformed & 0.018 & 0.557 & 0.860 & 0.308 & 0.988 & 21.2 & 76.4 & 4.68 & 20.1 & 0 \\
\bottomrule
\end{tabular}
\end{adjustbox}
\end{table}

\begin{table}[t]
\centering
\caption{Deformed-mesh quality with the regularizer disabled ($\lambda=0$) and enabled ($\lambda=200$) for the meshes that contain non-triangular cells.
Settings are otherwise those of Table~\ref{tab:current-aircraft-quality}.
Non-convex counts refer to cells made non-convex by the deformation.
No cell inverts in any run.}
\label{tab:regularizer-effect}
\small
\begin{tabular}{lrrrrr}
\toprule
Mesh & $\lambda$ & Min.\ $\sigma_e$ & P1 $\sigma_e$ & P5 $\sigma_e$ & Non-convex \\
\midrule
E175 panel, quad-dom. & 0 & 0.095 & 0.407 & 0.551 & 0 \\
 & 200 & 0.186 & 0.409 & 0.548 & 0 \\
E175 CFD, quad-dom. & 0 & $-0.312$ & 0.556 & 0.678 & 8 \\
 & 200 & 0.188 & 0.559 & 0.678 & 0 \\
E175 CFD, hex-dom. & 0 & $-0.426$ & 0.549 & 0.692 & 8 \\
 & 200 & $-0.381$ & 0.545 & 0.683 & 1 \\
C208 & 0 & $-0.198$ & 0.284 & 0.557 & 16 \\
 & 200 & 0.018 & 0.301 & 0.557 & 0 \\
\bottomrule
\end{tabular}
\end{table}

\FloatBarrier
\subsection{Execution Time}\label{sec:execution-time}
The programming language used for the current implementation is Python.
We measure the stage-resolved wall time of the algorithm for every mesh in Sec.~\ref{sec:current-aircraft-mesh-results} on one Apple M3 MacBook Air laptop (8 cores, 16 GB) at one, two, and three load steps, with the regularizer off ($\lambda=0$) and on ($\lambda=200$).
The timing starts after the initial setup (CAD import, mesh loading, and baseline projection) and stops after the final, deformed mesh is returned.
This is directly representative of the computational cost incurred during an optimization iteration.
We report the minimum value over three timing runs.

\begin{figure}[t]
\centering
\includegraphics[width=\textwidth]{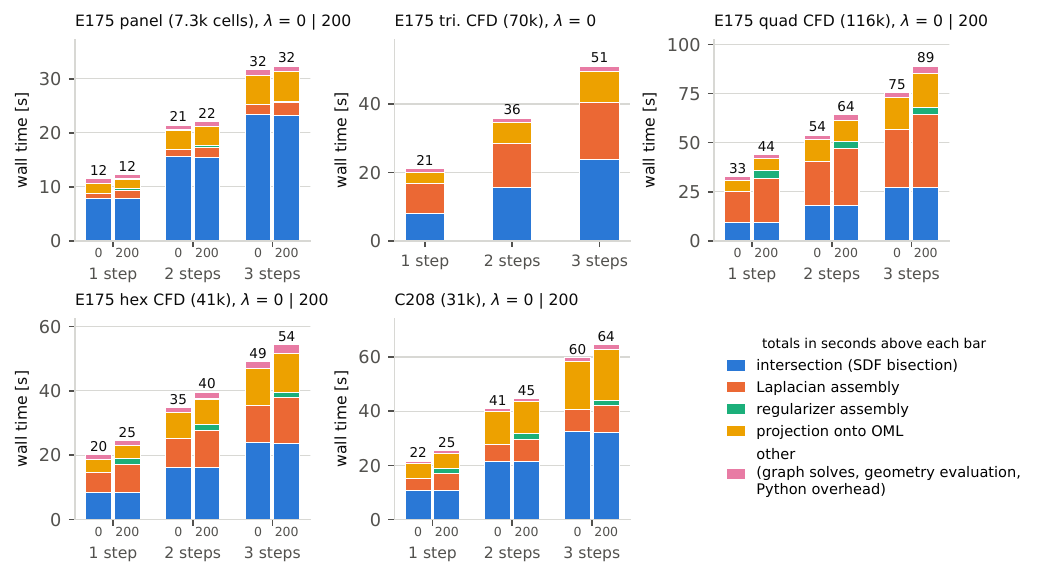}
\caption{End-to-end wall time of one design evaluation for one, two, and three load steps, stacked by stage.
Paired bars compare $\lambda=0$ (left) and $\lambda=200$ (right). ``Other'' includes the graph solves, sparse factorizations, geometry evaluation, and Python overhead.}
\label{fig:surface-end-to-end-timings}
\end{figure}

Figure~\ref{fig:surface-end-to-end-timings} shows the wall time for one evaluation, divided into the main computational stages.
The intersection solve takes 8--11 s per load step on every mesh and is largely independent of mesh size.
This is because it depends on the number of intersection vertices and the number of bisection iterations rather than on the total number of mesh vertices.
For smaller meshes, such as the E175 panel mesh, the intersection computation becomes the dominant cost and accounts for roughly 70\% of the total time for one load step.
The cost of the graph Laplacian matrix assembly and projections grows with mesh size, from 0.9 and 1.9 s on the panel mesh to 16.0 and 5.5 s on the 116k-cell quad-dominant mesh, respectively, indicating that for large meshes, the matrix assembly becomes dominant, which is expected.
Specifically, between 75\% and 85\% of the assembly time is used for evaluating the area-based edge weights of Eq.~\eqref{eq:edge-weight}.
The current implementation performs this task in serial on a per-edge basis.
Once the edge weights are computed, the actual assembly of the sparse matrices takes less than 1 s.
For the results shown, we use a sparse LU factorization (through SciPy), which takes at most 0.5 s.
While the specialized sparse SPD solver CHOLMOD~\cite{Chen_2008} performs the matrix factorization and solve two to three times faster, the overall wall time is largely unchanged because these steps account for at most 3\%.
The total wall time grows roughly linearly with the number of load steps, for example from 21 to 36 to 51 s on the triangulated CFD mesh.
This is expected because every load step repeats the intersection solve, edge weight computation, and the projection.
Enabling the regularizer adds 0.8--11.1 s at one load step, depending on the mesh, indicating that the loss of sparsity due to the regularizer is manageable.
Given the current implementation, substantial speedups are possible.
First, rather than using Python, a re-implementation in a compiled language like C or Fortran would reduce overhead and increase computational performance.
Second, the closest-point projections, which also drive the SDF evaluations of the intersection computation, are independent across vertices and can be parallelized.
Third, the projection warm starts, which involve projecting onto a triangulation of the CAD surface can be accelerated through spatial search structures like k-d trees instead of exhaustive searches.
None of these has been measured here.

\section{Application to Large-Scale MDO} \label{sec: lsdo}
We now present the results of a large-scale MDO study, demonstrating the surface mesh deformation method as an enabler of full-configuration aerodynamics under conceptual-level geometric design changes.
We solve one fuel-burn minimization problem for the E175 twice, once with a panel code and once with Euler CFD.
Both optimization cases are set up identically in terms of the geometry parameterization, mesh deformation tuning parameters, objective, design variables, constraints, optimizer and scaling.
The only difference is the aerodynamic solver and the corresponding OML discretizations, i.e., the surface meshes.
Rather than comparing the two aerodynamic solutions of the optimized design for the purpose of making design recommendations, the main goal is to demonstrate the mesh deformation method in a practical MDO problem.

\subsection{Problem Formulation}
The optimization considers a single cruise condition at Mach 0.65 and 25,000 ft.
The objective is the fuel weight given by the Breguet range equation,
\begin{equation}
    W_f = \left(1 - \exp\left(\frac{-R\, c_T\, g}{(L/D)\, V}\right)\right) W_0,
    \qquad \frac{L}{D}=\frac{W_0}{D},
    \label{eq:breguet}
\end{equation}
where $W_0$ is the gross weight, $D$ is the total drag, $R$ is the 2,000-km (1,080-nmi) design range, $c_T=1.9\times10^{-5}$ kg/(N\,s) (0.67 lb/lbf/h) is the thrust-specific fuel consumption of a representative General Electric CF34 turbofan engine, and $g$ is the gravitational acceleration.
The gross weight is computed implicitly as $W_0 = W_e(W_0) + W_p + W_f(W_0)$, where the empty weight $W_e$ follows the component weight relations of Raymer~\cite{Raymer_2012} with a fixed calibration factor to match the certified weight of the E175.
Since neither aerodynamic solver accounts for viscous effects, we augment the drag predictions of the Euler and panel codes with a parasite drag estimate, following the skin-friction and form-factor drag build-up by Raymer~\cite{Raymer_2012}.
We treat the components as point masses and we project their estimated locations onto the geometry such that design changes propagate to the computation of the center of gravity.

Table~\ref{tab: lsdo problem} summarizes the optimization problem.
There are 43 geometric design variables that define the planform of the lifting surfaces in terms of area and aspect ratio, the wing sweep, twist, camber, position, and incidence angle, the tail sweep and rotation angle, and the fuselage diameter.
We enforce several constraints: trim (lift and pitching moment balance), minimum payload mass, wing loading, tail volume coefficient, and static margin.
For the force and moment equilibrium, we normalize both residuals by fixed scales so that the normalization does not change with the design.
The payload mass scales with the cabin volume, which follows directly from the fuselage diameter, and must be at least 10,000 kg.

In the absence of a structural model, the wing-loading constraint is intended to bound the wing area within a reasonable range.
For longitudinal static stability, we require the static margin to be at least 5\% of the mean aerodynamic chord.
Rather than computing the analytic sensitivities of the pitching moment and lift with respect to the angle of attack, we use a first-order finite-difference approach, evaluating the aerodynamic solvers at the baseline angle of attack and at a perturbed value~\cite{Mader_2013}.
We choose this finite-difference approach, in large part, to avoid the expensive computation of second-order adjoint sensitivities, which most aerodynamic solvers do not provide.
Finally, we constrain the horizontal-tail volume coefficient $C_{V_T}$, which serves as an empirical measure of tail-sizing effects such as pitch damping~\cite{Raymer_2012}.

\begin{table}[!hbt]
\centering
\caption{Fuel-burn minimization problem solved with both the panel and the Euler aerodynamic model.}
\begin{tabular}{c l c c}
\hline\hline
 & \textbf{Variable/function} & \textbf{Quantity} & \textbf{Bounds/Constraints}\\
\hline
minimize & normalized fuel weight $W_f/W_{f,\text{ref}}$ & 1 & -- \\
\hline
w.r.t. & wing twist & 3 & $\pm 5^{\circ}$\\
 & wing camber (fraction of local chord) & 30 & $\pm 0.03$ \\
 & wing area $S_W$ ($\text{ft}^2$) & 1 & $565\leq S_W\leq 942$ \\
 & wing aspect ratio $AR_W$ & 1 & $6.3\leq AR_W\leq 10.5$ \\
 & wing sweep increment & 1 & $\pm 10^{\circ}$ \\
 & wing translation $\Delta x$ (ft) & 1 & $\pm 6.6$ \\
 & wing incidence & 1 & $-2^{\circ}$ to $4^{\circ}$ \\
 & tail area $S_T$ ($\text{ft}^2$) & 1 & $200\leq S_T\leq 300$ \\
 & tail aspect ratio $AR_T$ & 1 & $3.44\leq AR_T\leq 5.16$ \\
 & tail sweep increment & 1 & $\pm 5^{\circ}$ \\
 & tail incidence & 1 & $\pm 8^{\circ}$ \\
 & fuselage diameter scale $D_f/D_{f,0}$ & 1 & $0.8\leq D_f/D_{f,0}\leq 1.2$ \\
 & angle of attack $\alpha$ & 1 & $-1^{\circ}$ to $4^{\circ}$ \\
 & \emph{\# design variables} & 44 \\
\hline
subject to & minimum payload weight $W_p$ (lbf) & 1 & $W_p\geq 22{,}050$ \\
 & force equilibrium & 1 & $L-W_0=0$ \\
 & moment equilibrium & 1 & $M_{cg}=0$ \\
 & wing loading $W_0/S_W$ ($\text{lbf}/\text{ft}^2$) & 1 & $60\leq W_0/S_W\leq100$ \\
 & tail volume coefficient $C_{V_T}$ & 1 & $0.8\leq C_{V_T}\leq1.2$ \\
 & static margin (SM) & 1 & $\text{SM}\geq 0.05$ \\
 & \emph{\# constraints} & 6 \\
\hline\hline
\end{tabular}
\label{tab: lsdo problem}
\end{table}
Both optimizations use the SLSQP algorithm through the PySLSQP~\cite{Joshy_2024} and modOpt interfaces~\cite{modOpt}, with a requested accuracy of $10^{-4}$, a limit of 20 major iterations, and identical scaling of all design variables and constraints.

\subsection{Aerodynamic Models and Meshes}
\label{sec:aero-models-meshes}
The panel analyses use VortexAD~\cite{Scotzniovsky_2025,Scotzniovsky_2026}, a source--doublet panel method with Dirichlet boundary conditions.
The solver computes the induced drag in the Trefftz plane and accounts for compressibility through the Prandtl--Glauert correction~\cite{katz2001low}.
Since the panel code does not capture shock waves, we add a Korn-equation wave-drag estimate~\cite{Mason_1990}, which is largely negligible at this Mach number.
The Euler solution resolves compressibility effects, including wave drag, so no separate wave-drag estimate or compressibility correction is added.
We use the same quad-dominant panel mesh of Sec.~\ref{sec:current-aircraft-mesh-results}, which we deform in two load steps, with an area-stiffening exponent of $\chi=1.5$, and a regularization constant of $\lambda=200$.

The Euler analysis uses DAFoam~\cite{He_2020}, an adjoint framework built on OpenFOAM~\cite{Weller_1998}, with its steady compressible solver on a tetrahedral half-model volume mesh with 1.79 million cells.
After deforming the surface mesh (same number of load steps and values for $\chi$ and $\lambda$), we use a linear-elasticity model to propagate the surface mesh motion into the volume mesh.
The discrete adjoint sensitivity analysis of the aerodynamic quantities of interest is provided by DAFoam.
We embed these sensitivities in CSDL and couple them to the derivatives of the volume and surface deformation.

\subsection{Optimization Results}
\begin{figure}[!hbt]
    \centering
    \includegraphics[width=\textwidth]{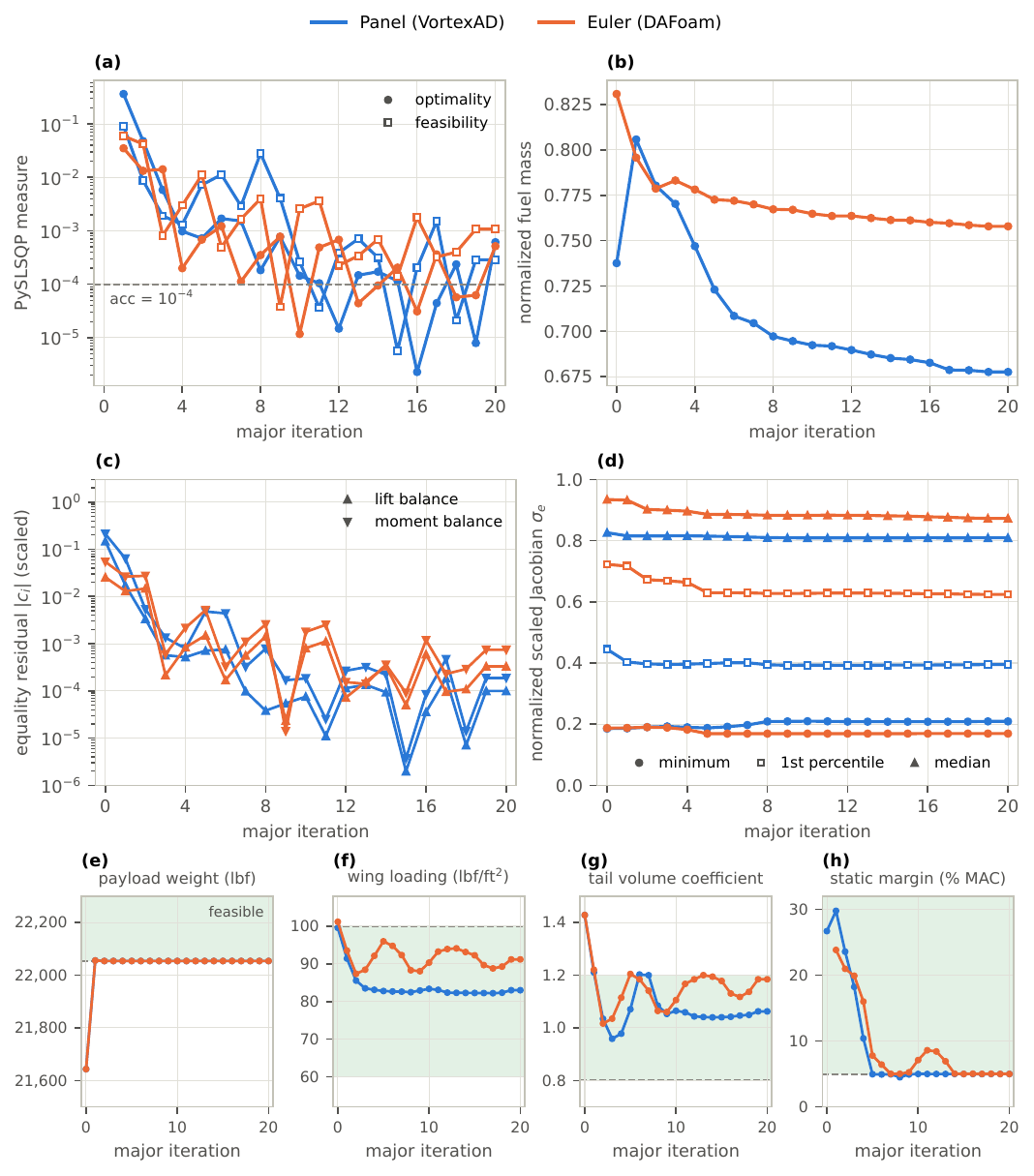}
    \caption{Convergence of the panel and Euler optimizations: (a) PySLSQP optimality and feasibility, (b) objective, (c) scaled residuals of the trim equality constraints, (d) normalized scaled Jacobian of the deformed panel and Euler mesh, and (e)--(h) inequality-constrained quantities at each major iterate, with feasible regions shaded and bounds dashed.
    The convergence of the payload constraint is identical in both optimizations.}
    \label{fig:panel-euler-convergence}
\end{figure}

In Fig.~\ref{fig:panel-euler-convergence} we compare the convergence history of the two optimization studies, which both stopped at the 20-major-iteration limit.
We achieved a reduction in optimality and feasibility of roughly two orders of magnitude within the first ten iterations, after which they fluctuated around the requested accuracy between $10^{-5}$ and $10^{-3}$.
We attribute this fluctuation, in part, to gradient noise stemming from the projections onto the OML geometry, which is only $C^0$ continuous across surface patch boundaries.
The objective shows a more gradual convergence trend with few fluctuations, changing by less than 0.25\% in either case over the last three iterations.

Figure~\ref{fig:panel-euler-convergence}c shows the convergence of the two scaled trim residuals.
At the final iterates, the lift differs from the gross weight by 0.01\% for the panel design and 0.04\% for the Euler design.
The moment residual is the net pitching moment about the center of gravity, normalized by $q_\infty S_W\,\text{MAC}$, and therefore a pitching-moment coefficient.
Its magnitudes at the two optima are $1.9\times10^{-4}$ and $7.4\times10^{-4}$.
Moving the center of gravity by 1.5 mm and 5.7 mm, respectively, would cancel these moments, confirming that both optimized designs are effectively trimmed for practical purposes.
Figures~\ref{fig:panel-euler-convergence}e--h show the four inequality constraints, with the green shaded region indicating the feasible region.
Both initial designs violate the payload and tail-volume constraints.
The initial design of the Euler-based model also exceeds the wing-loading bound.
The payload constraint becomes active at the first iteration and stays active in both runs.
For the panel-code-based optimization, the static margin constraint reaches the lower bound at the fifth iteration and stays active, while in the Euler-based optimization the lower static-margin bound is reached after 15 iterations.
At both final optimized designs, the payload and static-margin constraints are active, whereas the wing loading and tail volume coefficient constraints remain inactive, with the tail volume coefficient of the Euler-based design close to its upper bound.

Figure~\ref{fig:panel-euler-convergence}d shows the quality of the deformed surface meshes at every major iteration in terms of the normalized scaled Jacobian $\sigma_e$ of Sec.~\ref{sec:current-aircraft-mesh-results}.
No cell inverted or turned non-convex in either optimization.
On the panel mesh, the minimum stayed between 0.19 and 0.21 and the median decreased only from 0.83 to 0.81, tolerating significant geometry changes, with the wing area and span of the panel optimum growing by about 25\%.
For the triangulated Euler surface mesh, the minimum decreased from 0.19 to 0.17 and the median from 0.93 to 0.87, mostly during the first five iterations.
The results confirm that the surface mesh deformation algorithm is able to preserve reasonable mesh quality throughout the optimization.

Table~\ref{tab:panel-euler-results} lists the main design variables and constraint values.
Even though the baseline geometry is the same for both models, the fuel weight, lift-to-drag ratio, and static margin depend on the predicted drag and moments, so we report these values for both models.
The baseline values are at each model's trim point, where both designs violate the payload and tail-volume constraints, and the Euler-based analysis violates the wing-loading constraints.
Relative to each model's trimmed baseline, the optimized fuel weight is 25.9\% lower for the panel run and 8.9\% lower for the Euler run.
Because both baseline designs are infeasible, these reductions in fuel burn are not solely due to aerodynamic improvements, but include the cost of satisfying the constraints.

\begin{table}[!hbt]
\centering
\caption{Baseline and optimized designs for the panel and Euler runs.
The baseline geometry is common to both runs; its aerodynamics-dependent values are given for each model.
Baseline values are given at each model's trim point, obtained by adjusting the angle of attack and the tail incidence with that model.}
\label{tab:panel-euler-results}
\begin{adjustbox}{max width=\textwidth}
\begin{tabular}{l c c c c c c c c}
\toprule\toprule
\textbf{Design} &
  $\boldsymbol{W_f}$ (lbf) &
  $\boldsymbol{L/D}$ &
  $\boldsymbol{AR_W}$ &
  $\boldsymbol{S_{W}}$ (ft$^2$) &
  $\boldsymbol{AR_T}$ &
  $\boldsymbol{S_{T}}$ (ft$^2$) &
  $\boldsymbol{\Delta x}$ (ft) &
  $\boldsymbol{SM}$ (\%) \\
\midrule
Baseline, panel model & 9,262 & 14.5 & 8.4 & 753 & 4.30 & 250 & 0.0 & 22.7 \\
Baseline, Euler model & 8,425 & 15.8 & 8.4 & 753 & 4.30 & 250 & 0.0 & 26.6 \\
Panel optimized & 6,860 & 19.9 & 10.5 & 931 & 5.16 & 200 & $-4.8$ & 5.0 \\
Euler optimized & 7,673 & 17.9 & 10.5 & 857 & 3.44 & 200 & $-5.7$ & 5.0 \\
\bottomrule\bottomrule
\end{tabular}
\end{adjustbox}
\end{table}

\begin{figure}[!hbt]
    \centering
    \includegraphics[width=0.71\textwidth]{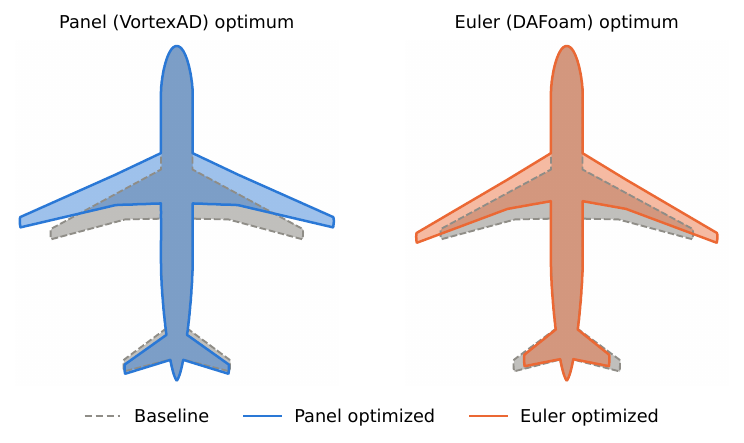}
    \caption{Optimized planforms of the panel (left) and Euler (right) results overlaid on the baseline (dashed).}
    \label{fig:panel-euler-planforms}
\end{figure}

Figure~\ref{fig:panel-euler-planforms} overlays the optimized planforms on the baseline.
Both optima reach the upper bound on wing aspect ratio and the lower bound on tail area.
Both enlarge the wing, extend the span, and move the wing forward by about 5 ft.
The differences between the optimized designs reflect the modeling assumptions of the aerodynamic solvers.
The Euler optimum increases the wing sweep (aft) by $4.5^\circ$, whereas the panel optimum sweeps the wing forward by $2.1^\circ$.
This is consistent with the compressibility effects that only the Euler model resolves, since aft sweep delays the onset of shock waves.
The panel code predicts less drag overall, allowing the optimized design to have a larger wing and a higher $L/D$.
The tail aspect ratio reaches opposite bounds in the two runs, with the panel-based optimum increasing the tail's aspect ratio, while the Euler result has a smaller aspect ratio.
The fuselage diameter scale is identical in both optima, because the active payload constraint depends only on the cabin volume and is not dependent on the aerodynamic solution.

\begin{figure}[!hbt]
    \centering
    \includegraphics[width=\textwidth]{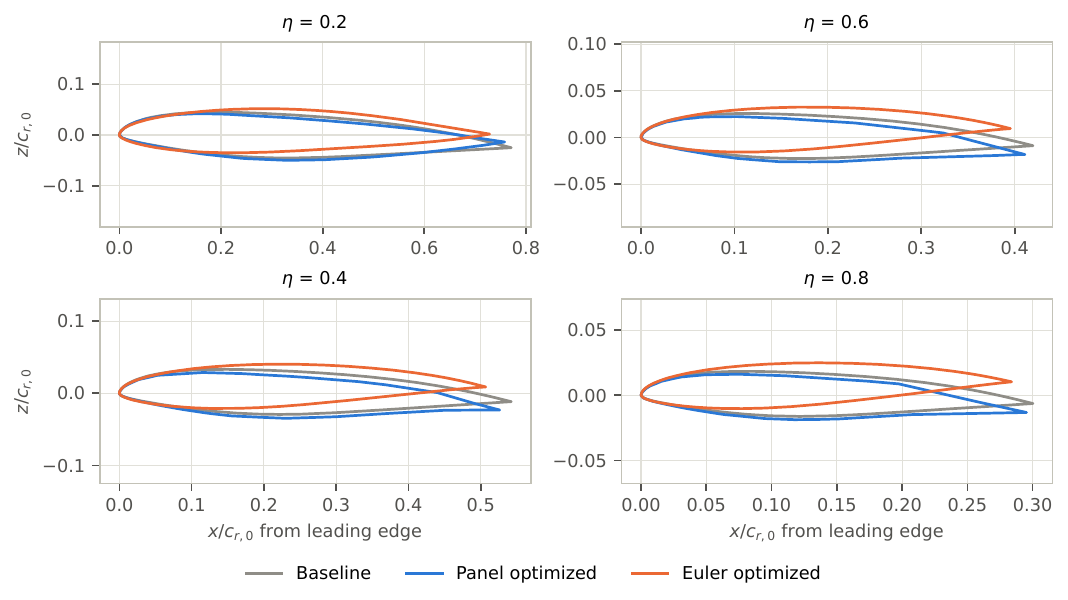}
    \caption{Wing sections of the baseline and the two optimized designs at four fractions $\eta$ of each design's semi-span, with leading edges aligned and coordinates scaled by the baseline root chord.}
    \label{fig:panel-euler-sections}
\end{figure}

Figure~\ref{fig:panel-euler-sections} compares wing sections at four fractions $\eta$ of each design's semi-span, with the leading edges aligned and all coordinates scaled by the baseline root chord.
The sections show the geometric incidence of the wing, without the angle of attack.
Relative to the root, the panel optimum twists the tip leading edge up by $3.4^\circ$, whereas the Euler optimum twists the leading edge down by $2.9^\circ$, a conventional washout.
The panel optimum thereby shifts lift outboard.
The camber changes are moderate in both cases, and two panel camber coefficients reach their lower bound.

\begin{figure}[p]
    \centering
    \includegraphics[width=\textwidth,height=\dimexpr\textheight-5\baselineskip\relax,keepaspectratio]{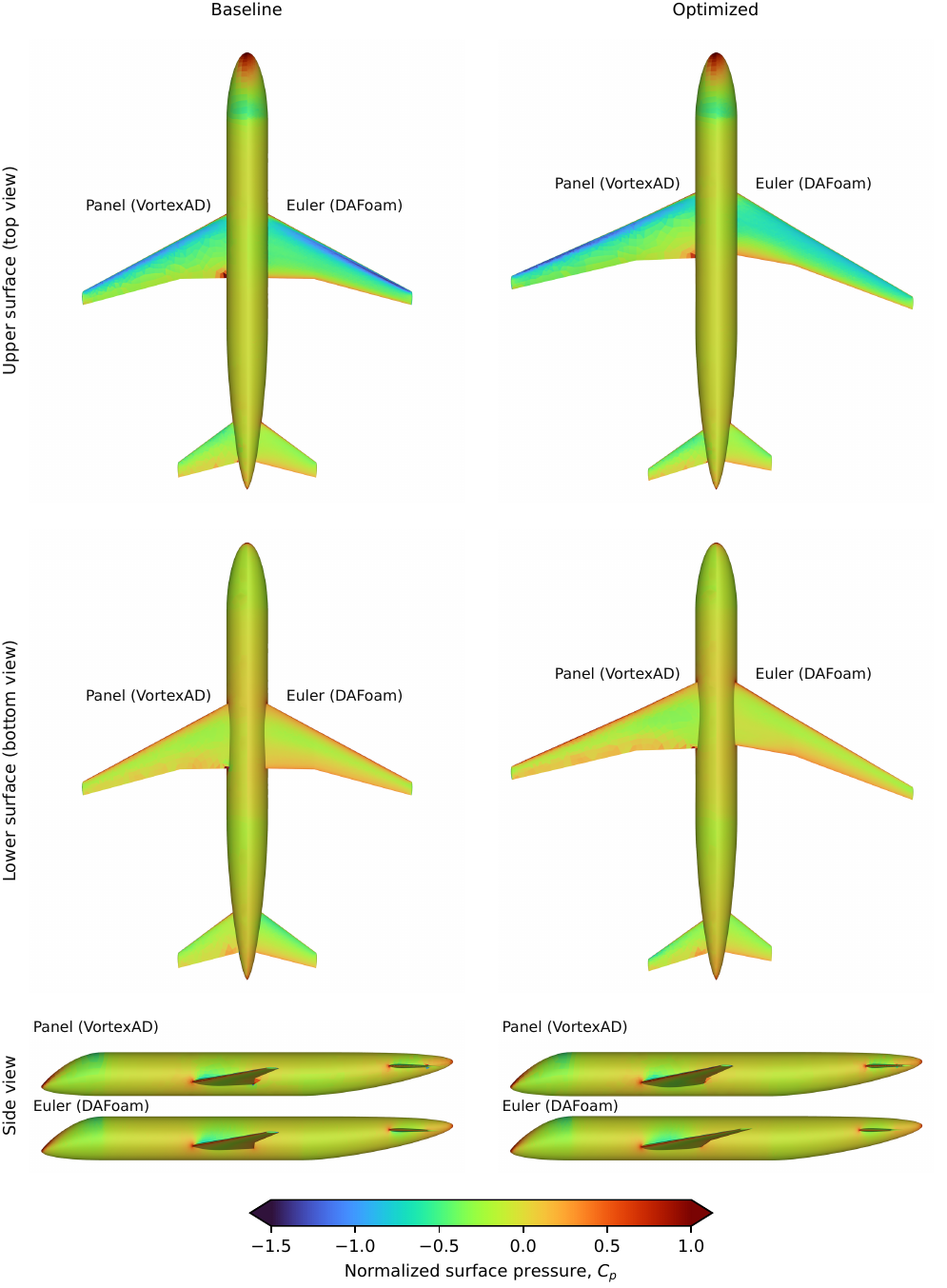}
    \caption{Surface pressure coefficients of the baseline (left column) and optimized (right column) designs.
    In the top and bottom views, the left half of each aircraft shows the panel solution and the right half shows the Euler solution.
    In the side views, the panel solution is above the Euler solution.}
    \label{fig:panel-euler-pressure}
\end{figure}

Figure~\ref{fig:panel-euler-pressure} compares the pressure coefficients of the two models on the baseline and optimized designs.
At the baseline, the models agree on the overall pattern, with suction near the upper-surface leading edge of the wing, and stagnation at the nose and leading edges.
The panel model predicts a higher stagnation pressure coefficient, about 1.3 rather than 1.1, a known consequence of applying the Prandtl--Glauert correction near stagnation, where its small-perturbation assumption does not hold~\cite{anderson1990modern}.
The panel-optimized wing carries strong suction on its outboard upper surface, consistent with its outboard twist, whereas the Euler-optimized wing shows a more uniform, weaker suction at its higher angle of attack.

Table~\ref{tab:panel-euler-runtime} compares the computational cost of the two runs.
The panel optimization ran on a laptop, and the Euler optimization ran on 112 MPI ranks across four cluster nodes, making a direct comparison of the wall-clock times impractical.
In the panel run, the dense panel-method derivative dominated both time and memory.
Both runs required 20 function evaluations and 20 gradient evaluations, indicating that no additional function evaluations were needed for line searches despite the large geometric changes.
Together with the optimization convergence histories, these results support the correct implementation of the adjoint-based sensitivities.

\begin{table}[!hbt]
\centering
\caption{Computational cost of the panel and Euler optimizations.
The panel memory is the footprint of one panel-method Jacobian evaluation. Swap space was used beyond the available RAM.
The Euler memory is the largest resident memory of any node, as reported by the job scheduler.}
\label{tab:panel-euler-runtime}
\begin{adjustbox}{max width=\textwidth}
\begin{tabular}{l c c}
\toprule\toprule
 & \textbf{Panel (VortexAD)} & \textbf{Euler (DAFoam)} \\
\midrule
Hardware & laptop, Apple M3, 8 cores, 16 GB & cluster, 4 nodes \\
Parallelism & 1 process, multithreaded & 112 MPI ranks \\
Memory & about 26 GB peak & about 140 GB per node, peak \\
Wall-clock time (h) & 8.3 & 12.7 \\
Function / gradient evaluations & 20 / 20 & 20 / 20 \\
Flow solutions & 40 & 40 \\
\bottomrule\bottomrule
\end{tabular}
\end{adjustbox}
\end{table}

\subsection{Discussion and Limitations of Results}
\label{sec:discussion-limitations}
We interpret these optimization results as a demonstration of the proposed mesh deformation algorithm in a realistic MDO workflow, rather than as a redesign of the E175.
The problem includes enough geometric freedom to test the deformation algorithm's ability to enable full-configuration aerodynamics in a practical, conceptual-level MDO study; however, the accuracy of the disciplinary models is limited by the respective modeling assumptions.
In addition to the previously mentioned modeling assumptions of the panel code and Euler CFD solver, there is no physics-based structural model and the component weight build-up model carries a high degree of uncertainty.
Modeling aeroelastic effects would almost certainly result in different optimization results.
For example, the increased lift in the outboard section of the wing in the panel-optimized design would likely require a heavier structure, undoing some of the aerodynamic benefits of the current design.
The other discipline models are also limited in their scope, as we do not model dynamic stability and control and do not consider an engine model.
In addition, we only consider a single cruise condition, neglecting other important sizing conditions, such as takeoff, climb, or maneuver conditions.
Given the limitations of our computational system model along with the differences in the optimized designs, an important conclusion is that simply enabling full-configuration aerodynamics in large-scale conceptual design is far from sufficient to make informed design decisions.
The conceptual design engineer must critically evaluate the tradeoffs between optimization results within the applicability and accuracy of a given computational model.

The limitations of the present MDO study are acceptable for the purpose of this paper.
The primary objective is to show that the proposed mesh deformation algorithm supports large-scale gradient-based optimization with full-configuration aerodynamics.
Both optimizations provide a reasonable stress test with geometric design changes as large as a quarter of the wing area, with only minor degradation in mesh quality and zero element inversions.
Increasing the fidelity of the physics-based models is a natural next step.
Future work should couple the mesh deformation algorithm to viscous aerodynamics and include aerostructural, propulsive, and (dynamic)stability models.
This would significantly improve the realism and accuracy of the current study.
Moreover, due to the computational cost of high-fidelity physics-based models, multifidelity surrogate models are an attractive option to include more design conditions within a tractable computational budget.
By combining many inexpensive low-fidelity model evaluations with a few high-fidelity ones, these surrogates can reduce computational cost by several orders of magnitude while achieving comparable accuracy to the purely physics-based models~\cite{Kennedy_2000,Forrester_2007,Peherstorfer_2018,FernandezGodino_2019}.
Since many of these approaches still require a surface (and volume) mesh, the proposed mesh deformation method would remain a potentially useful enabler.

\section{Conclusion}

Large-scale multidisciplinary design optimization of aircraft concepts requires differentiable analyses that remain robust under large geometric changes.
Full-configuration aerodynamic models, such as panel codes and CFD, capture the aerodynamics of the whole aircraft more accurately than the empirical and low-fidelity models commonly used in conceptual design.
However, they often require conforming surface meshes, which are difficult to maintain under large geometric changes of independently parameterized components such as translations or rotations, which can significantly alter component intersections.
To address this, we made two contributions.
The first contribution is a differentiable surface mesh deformation method for conceptual-level geometric changes of independently parameterized, intersecting components.
The method has three main steps.
First, it updates the discrete intersection vertices via a one-dimensional bisection method, leveraging component signed-distance functions.
It then propagates the resulting intersection motion to the remaining mesh vertices by solving a sparse least-squares problem based on a graph Laplacian approach, augmented with a regularization term that penalizes non-affine deformations.
The last step is a re-projection of the mesh onto the OML geometry, modeled as parametric CAD surfaces.
Assuming fixed mesh connectivity, converged solutions of nonlinear solvers, and unchanged intersection topologies, the proposed method is compatible with adjoint-based sensitivity analysis.

We then validated the method by applying large geometry changes to four discretizations of a representative Embraer 175 geometry with different cell types and mesh sizes ranging from 7k to 116k elements.
The wing moved 4.2 m aft, about 1.2 mean aerodynamic chord lengths, grew 25\% in area, and rotated by $7^\circ$, while the horizontal tail rotated by $14.4^\circ$ and the fuselage diameter increased by 24\%.
No cell inverted on any mesh, and the median scaled Jacobian decreased by at most 1.8\% relative to the baseline.
Only the hex-dominant CFD mesh developed a single non-convex cell, at a tail trailing-edge root whose initial element had a nearly non-convex corner.
Without the non-affinity regularizer, the quad- and hex-dominant meshes each developed eight non-convex cells; the regularizer removed all eight on the quad-dominant mesh and all but one on the hex-dominant mesh, while leaving the bulk of the quality distribution essentially unchanged.
A second test case of a Cessna 208 geometry tested a different kind of intersection: a strut--wing attachment.
A 6\% (0.945-m) outboard shift of the attachment created no inverted or non-convex cells, and the median scaled Jacobian decreased by 1.1\% relative to the baseline.
Excluding the one-time setup cost, one evaluation of the surface mesh deformation took 22 to 64 s on the four E175 meshes and 25 s on the C208 mesh on one laptop.

Our second contribution was a demonstration of the method on a practical large-scale MDO problem.
We solved a fuel-burn minimization problem of the E175 concept with 44 design variables and six constraints, using both a panel code and Euler CFD.
The design-variable bounds allowed large geometric changes such as $\pm25\%$ in wing area and aspect ratio.
In both optimizations, the optimality and feasibility measures decreased by roughly two orders of magnitude, the objective changed by less than 0.25\% over the final three iterations, and all constraints were satisfied to within practical engineering tolerances.
The method successfully deformed the quad-dominant panel mesh and the triangulated CFD mesh through all 20 major iterations without inverting a cell.
The two optimized designs share certain geometric features but differ in sweep, twist, and wing size, which can be attributed, in part, to the differences between the two aerodynamic models.
Collectively, these results suggest that the proposed method may be useful in enabling full-configuration aerodynamic models earlier in the conceptual design stage within gradient-based workflows and help engineers make configuration-level decisions with more confidence.

Despite these promising results, several limitations remain.
The method preserves mesh connectivity and the topology of the component intersections, so a design change that creates or removes an intersection requires new setup data and potentially remeshing.
In addition, the method does not provide mathematical guarantees for element validity.
Load stepping and the non-affinity regularizer reduce the risk of inversion but do not eliminate it.
For the large-scale MDO study, the optimizations stalled near the requested accuracy, which we attribute, in part, to gradient noise from projecting onto parametric CAD surfaces that are only $C^0$ continuous across patch boundaries.
Within these limits, the method maintains conforming surface meshes with reasonable quality under the large geometric changes typical of conceptual design and can therefore enable full-configuration aerodynamic models at that stage.
Future work includes improving computational efficiency through compiled and parallel evaluations of the intersection and projection computations, integrating viscous aerodynamics and structural and aeroelastic models, and considering multiple design conditions.

    \section*{Acknowledgments}
The material presented in this paper is supported, in part, by NASA under award no. 80NSSC23M0217.

We acknowledge the use of generative AI tools in preparation of this work.
ChatGPT (OpenAI) assisted in proofreading and language editing, and Codex (OpenAI) and Claude Code (Anthropic) assisted in implementing portions of the research code used to generate the results.
The development and design of the algorithm, formulation of the test problem, and interpretation of the results were done entirely by the authors.

    \section*{References}

    \printbibliography[heading=none]

\end{refsection}

\end{document}